\documentclass[letterpaper,11pt]{article}
\usepackage[margin=1in]{geometry}
\usepackage{amsmath,amsthm,amssymb,mathtools}
\usepackage{graphicx,xcolor,tikz,subcaption,enumitem}
\usepackage{setspace,titling,needspace}
\usepackage[pagebackref=true,colorlinks,urlcolor=blue,linkcolor=purple,citecolor=blue,
  bookmarks,bookmarksopen,bookmarksnumbered,pdfencoding=auto,
  pdftitle={One Tree per Euclidean Dimension}]{hyperref}
\usepackage[capitalise,nameinlink]{cleveref}

\theoremstyle{plain}
\newtheorem{theorem}{Theorem}
\newtheorem{lemma}[theorem]{Lemma}

\newtheorem{corollary}[theorem]{Corollary}
\theoremstyle{definition}
\newtheorem{definition}[theorem]{Definition}
\numberwithin{equation}{section}
\newcommand{\R}{\mathbb R}
\newcommand{\Z}{\mathbb Z}
\newcommand{\norm}[1]{\lVert #1\rVert}
\newcommand{\dist}{\operatorname{dist}}
\newcommand{\tset}{\mathcal T}
\newcommand{\polylog}{\mathrm{polylog}}
\definecolor{tblue}{RGB}{29,81,176}
\definecolor{tred}{RGB}{202,47,55}
\definecolor{pathorange}{RGB}{222,112,9}

\DeclareMathOperator{\tc}{tc}
\DeclareMathOperator{\hpf}{hpf}
\DeclareMathOperator{\scov}{sc}
\DeclareMathOperator{\diam}{diam}
\newcommand{\AN}{\dim_{\mathrm{AN}}}

\definecolor{tree}{HTML}{1F3B5A}
\definecolor{segment}{HTML}{006D63}
\title{Euclidean Tree Covers: Sparse Cover and Assouad-Nagata Dimension}

\author{Yu Chen\thanks{National University of Singapore. Email: {\tt yu.chen@nus.edu.sg}.} \and Zihan Tan\thanks{University of Minnesota. Email: {\tt ztan@umn.edu}.} \and Hangyu Xu\thanks{University of Science and Technology of China. Email: {\tt hangyuxu@mail.ustc.edu.cn}. Supported in part by NSFC Grant 62272431.}} 
\date{December 30, 2026}
\begin{document}
\hypersetup{pageanchor=false}
\begin{titlepage}
\maketitle
\thispagestyle{empty}

\begin{abstract}
Given an $n$-point metric space $(X, d_X)$, a tree cover $\mathcal{T}$ is a family of $k$ trees on $X$ such that every pair of points in $X$ admits a low-distortion path in at least one tree $T \in \mathcal{T}$. 
A central focus of research on tree covers is the trade-off between the number of trees $k$ and the distortion.

We study the minimum number of trees required for constant-distortion tree covers in Euclidean space. Previously, the best-known lower bound was $3$ trees for $\mathbb{R}^3$, while the long-standing upper bound in $\mathbb{R}^d$ was $d+1$. In this paper, we resolve this gap by proving that $d$ is the exact minimum number of trees needed to approximate all pairwise distances within a constant factor for every finite subset of $\mathbb{R}^d$.

Our approach to the upper bound is to recursively trisect a grid into
blocks and connect incident blocks through shared corners, which we
call doors. For the lower bound, we show that every finite metric
space admitting a cover by $k$ trees of distortion $\alpha$ also admits,
at every radius $r>0$, a $(k+1)$-sparse cover with maximum
part diameter $O_{k,\alpha}(r)$. This characterizes the minimum size of constant-stretch tree covers in terms of Assouad-Nagata dimension up to a tight additive error of one.
\end{abstract}
\end{titlepage}

\newpage
\thispagestyle{empty}
\clearpage
\pagenumbering{arabic}
\hypersetup{pageanchor=true}
\section{Introduction}\label{sec:intro}

Given an $n$-point metric space $(X,\rho)$. For $\alpha\ge1$ and an integer $k\ge1$, an \emph{$(\alpha,k)$-tree cover} of $X$ is a family $\tset$ of $k$ weighted dominate trees on $X$ satisfying
\begin{equation}\label{eq:tree-cover}
 \rho(x,y)\le \min_{T\in\tset}\dist_T(x,y)\le \alpha\cdot\rho(x,y),
\end{equation}
for every pair of vertices $x,y\in X$,
where $\dist_T(x,y)$ is the length of the path from $x$ to $y$ in $T$. The \emph{size} of the cover is $k$, and its \emph{distortion/stretch} is $\alpha$~\cite{bartal2022covering,CTX2026}. 

The notion of tree covers was introduced by Awerbuch
and Peleg \cite{awerbuch1992routing} and Awerbuch, Kutten, and Peleg \cite{awerbuch1991buffer}. There is a line of work studies tree covers, including \cite{gupta2005traveling,chan2016hierarchical,bartal2003metric,thorup2005approximate,mendel2007ramsey}. As a fundamental approach to approximating metrics by trees, tree covers also have many applications including approximating low-dimensional Euclidean spaces \cite{arya1995euclidean,chang2024optimal}, routing
\cite{awerbuch1992routing,gupta2005traveling,awerbuch1991buffer,chan2016hierarchical}, network design \cite{gupta2006oblivious}, distance oracles \cite{thorup2005approximate,mendel2007ramsey}, Ramsey tree covers \cite{bartal2003metric,bartal2022covering}, Steiner Point Removal \cite{chang2023covering,chang2023resolving,chang2024shortcut}, and many others. 

For general $n$-point metrics, Bartal, Fandina, and Neiman~\cite{bartal2022covering} constructed Ramsey tree covers on $k$ trees of stretch $\widetilde{O}(n^{1/k})$, where  each point has a home tree approximating its distances to all other points, which is already tight for Ramsey tree covers. For general metrics, Chen, Tan, and Xu~\cite{CTX2026} showed that for
every fixed $k\ge 2$, there exist $n$-point metrics on which any cover
by $k$ trees requires stretch $\Omega_k(n^{1/2^{k-1}})$. Subsequently,
Chen, Huang, Tan, and Xu~\cite{CHTX2026} established a lower bound of
$\Omega_k(n^{1/(k-1)^2})$ for every fixed $k\ge 3$. More recently,
Petruschka, Petruschka, and Tzalik~\cite{PPT2026} obtained an upper
bound of $n^{O(1/k^2)}\log n$ on the stretch of covers by $k$ trees,
matching the dependence on $k$ in the exponent up to constant factors.

Thus, for general metrics, the worst-case stretch grows polynomially
with $n$ for any fixed number of trees. This raises the natural question
of which metric families admit tree covers whose size and stretch are
both independent of $n$. A particularly well-studied example is
fixed-dimensional Euclidean space, where $d+1$ trees are known to
suffice for stretch depending only on $d$. Determining the optimal
number of trees in this setting was posed as an open problem by
Bikeev, Kupavskii, and Turevskii~\cite{bikeev2025treecoverssize2}.
\begin{quote}
\emph{How many trees are needed to cover every finite metric in $\R^d$ with constant distortion?}
\end{quote}

Le, Pham, Than, and Tran~\cite{LPTT2026} showed that $3$ trees suffice for the shortest-path metric of every $H$-minor-free graph, with stretch depending only on $H$. They also constructed $n$-vertex planar graphs on which every cover by two trees has stretch $\Omega(n^{1/5})$. Chan's shifting method~\cite{Chan1998} gives $d+1$ trees of stretch $O_d(1)$ for finite metric in $\R^d$~\cite{Conde2013}. In the Euclidean plane, two trees suffice for constant stretch by Bikeev, Kupavskii, and Turevskii \cite{bikeev2025treecoverssize2}, Le, Milenkovi\'c, Solomon, and Zhang~\cite{LMSZ2026}, and Chen, Tan, and Xu~\cite{CTX2026}.

\paragraph{Our results.}
We show that the minimum number of trees needed to cover metrics in $\mathbb{R}^d$ is exactly $d$, which answer the open question by Le et al.~\cite{LMSZ2026} and Bikeev et al.~\cite{bikeev2025treecoverssize2}.\footnote{See also the concurrent results of Wang~\cite{Wang26} and of Chervonenkis and Kupavskii~\cite{CK26}.}

\begin{theorem}[Euclidean tree covers]\label{thm:main}
For every integer $d\ge1$, there is a constant $\alpha_d$ such that every nonempty finite metric $X$ in $\R^d$ admits an $(\alpha_d,d)$-tree cover. For $d\ge2$ and any constant $\alpha\ge1$, some nonempty finite metric in $\R^d$ admits no $(\alpha,d-1)$-tree cover.
\end{theorem}

Le et al.~\cite{LPTT2026} ask the same question for doubling metrics. A metric space is \emph{$D$-doubling} if every ball can be covered by at most $2^D$ balls of half the radius~\cite{GKL2003}. For finite $D$-doubling metrics, Bartal, Fandina, and Neiman~\cite{bartal2022covering} give $O(D\log(D+1))$ trees with stretch $O(D)$.

\begin{corollary}[Doubling metrics]\label{cor:doubling}
Let $D\ge1$ be an integer. Every nonempty finite metric $X$ in a $D$-doubling metric space admits a tree cover of size $D+1$ and stretch $O_D(1)$. The $D$-doubling space $(\R^D,\norm{\cdot}_\infty)$ requires exactly $D$ trees for a constant stretch over its finite subsets.

For the class of finite $D$-doubling metrics, the minimum number of trees needed to guarantee stretch depending only on $D$ is $\Theta(D)$.
\end{corollary}

For \Cref{thm:main}, we construct $d$ trees of unit grid edges on $n$-point $d$ dimensional grid and transfer the bound to arbitrary finite point sets by scaling. 
For $d\ge2$, we prove that $d-1$ trees require polynomial stretch on $d$ dimensional grids (\Cref{cor:polynomial}). This holds even for \emph{Steiner tree covers}~\cite{LMSZ2026}, in which each tree may have additional vertices and nonnegative edge lengths.

As observed in \cite{LPTT2026}, the toroidal grids in \cite{CTX2026} embed into $\R^3$ with constant distortion and hence give a lower bound of three trees in dimension three. For general $d$, Bikeev et al.~\cite{bikeev2025treecoverssize2} prove a lower bound of $\lceil(d+1)/2\rceil$ trees for \emph{strong} tree covers of the grid. In their model, the tree chosen for a pair must serve all pairs between the endpoints' unit $\ell_\infty$-neighborhoods.

\paragraph{From tree covers to sparse neighborhood covers.}
Our method to prove the lower bound of \Cref{thm:main} also shows a close connection between tree covers and sparse neighborhood covers and Assouad–Nagata dimension.

A $k$-\emph{sparse neighborhood cover}~\cite{AP1990} at radius $r$ consists of sets of diameter $D$ such that each $r$-ball lies in one set with sparsity $k$ and stretch $D/r$. Write $\scov(X)$ for the smallest number of sets per point over all radii and finite subspaces. From $k$ trees of constant stretch we obtain a constant-stretch $(k+1)$-sparse neighborhood cover on arbitrary metric space.

For a nonempty metric space $X$, let $\tc(X)$ be the least number of trees that suffice for every nonempty finite subset of $X$ with a constant stretch. Let $\hpf(X)$ denote the minimum number of hierarchical partition families needed to contain each ball in a part of comparable diameter at the appropriate scale~\cite{bartal2022covering,LPTT2026}. The \emph{Assouad--Nagata dimension} $\AN(X)$ is the least integer $n\ge0$ such that for every $r>0$, $X$ has a cover by sets of diameter $O(r)$ in which each $r$-ball \emph{meets} at most $n+1$ sets~\cite{Assouad1982,LS2005}. We give the precise definitions of these parameters in \Cref{sec:preliminaries} and \Cref{sec:parameters}.

\begin{theorem}[Tree covers and AN dimension]\label{thm:parameters}
For every nonempty metric space $X$,
\[
 \tc(X)\le\hpf(X)=\scov(X)=\AN(X)+1\le\tc(X)+1.
\]
\end{theorem}

Le et al.~\cite{LPTT2026} construct a cover by $k+1$ trees from a bound of $k$ on the Assouad-Nagata dimension, using the hierarchical partition families and the reduction of Bartal, Fandina, and Neiman~\cite{bartal2022covering}. Together with our conversion from trees, this gives
\[
 \AN(X)\le\tc(X)\le\AN(X)+1.
\]
In Euclidean space, \Cref{thm:main} and the lower bound $\scov(\R^d)\ge d+1$ show that $d$ trees suffice even though $d+1$ hierarchies are necessary.

\Cref{sec:lower,sec:grid} prove the lower and upper bounds in \Cref{thm:main}, respectively. We prove \Cref{thm:parameters} in \Cref{sec:parameters} and derive \Cref{cor:doubling} in \Cref{app:doubling}.

\paragraph{Independent and concurrent work.} We obtained our results independently of concurrent work by Wang~\cite{Wang26} and by Chervonenkis and Kupavskii~\cite{CK26}. Both papers also prove that exactly \(d\) trees are necessary and sufficient for constant-distortion tree covers in \(\mathbb R^d\). All three upper bounds use recursive trisections of a grid, although the constructions and analyses differ. The lower-bound proofs are substantially different. Wang uses covering dimension and a Mazurkiewicz manifold theorem of Karassev et al. Chervonenkis and Kupavskii color pairs of points by trees and apply Alexandroff's theorem on Cantor manifolds. Our proof is combinatorial and establishes a quantitative transformation from tree covers to sparse partition covers in arbitrary finite metric spaces. This transformation yields a polynomial lower bound on the distortion of tree covers of size \(d-1\) in \(\mathbb R^d\) and, more generally, characterizes the minimum size of constant-stretch tree covers in terms of Assouad–Nagata dimension up to an additive error of one.

\section{Technical Overview}\label{sec:overview}

In this section, we provide a high-level overview of our approaches.

\subsection*{Lower Bound}\label{sec:lower-overview}
Given $k$ trees that cover a finite metric space $(X,\rho)$ with stretch $\alpha$, we will show that for every $r>0$, there exist $k+1$ partitions of $X$ into parts of diameter $O_{k,\alpha}(r)$ such that every $r$-ball is contained in a single part of at least one partition. This yields a $(k+1)$-sparse neighborhood cover with constant stretch. In $\R^d$, a constant-stretch sparse neighborhood cover requires multiplicity at least $d+1$ (\Cref{lem:sc-euclidean}) by Lebesgue's covering theorem~\cite{Engelking1978}. Thus, $\tc(\R^d)+1 \ge \scov(\R^d) \ge d+1$, which implies $\tc(\R^d) \ge d$.

\paragraph{Reduction to $(k+1)$-coloring.}
To construct such a sparse neighborhood cover, it suffices to color the points of $X$ with $k+1$ colors such that, within each color class, every $2r$-connected monochromatic component has diameter $O_{k,\alpha}(r)$ in $\rho$. Indeed, the $r$-neighborhoods of distinct components of the same color are disjoint, since any point lying in both would yield a step of length at most $2r$ between them. For each color, these $r$-neighborhoods, together with the remaining points as singletons, form a partition of $X$. Thus, it remains to construct a $(k+1)$-coloring according to the given $k$ trees.

\paragraph{Two colors for one tree.}
We begin with the case of a single tree, which serves as the basic building block for the general construction.

Given a single tree $T$, we aim to construct a $2$-coloring of its vertices. However, the shortest-path metric $d_T$ is unsuitable for this purpose, as a zig-zag chain of $2t$-components can have a large diameter in $d_T$ even when the points are close in the underlying metric $\rho$. We therefore consider an alternative metric called the \emph{diameter distance}~\cite{BM2020}, where $q_T(x,y)$ is defined as the $\rho$-diameter of the vertices along the unique $x$--$y$ path in $T$. This metric lies between $\rho(x,y)$ and $d_T(x,y)$ and satisfies several useful properties. Most importantly, a monochromatic $2t$-component has a large diameter only when some of its points are actually far apart in $\rho$.

We now show that two colors suffice to bound the diameter of every monochromatic $t$-component in $q_T$ by $6t$. First, we delete all edges whose endpoints have diameter distance greater than $t$, root each remaining connected component, and mark its root. Along each root-to-vertex path, we place a new mark whenever the diameter distance from the previous mark first exceeds $t$, and alternate colors at each mark. This partitions the trees into pairwise separated monochromatic components. A key observation is that any path of diameter at most $t$ cannot contain two consecutive marks. Consequently, any $t$-chain of vertices remains close to a common mark (\Cref{lem:tree}), thereby keeping its diameter small.

\begin{figure}[!htbp]
\centering
\begin{tikzpicture}[x=1cm,y=-.62cm,font=\small,line join=round,line cap=round,
  branch/.style={draw=tree!75,line width=.85pt},
  vertex/.style={circle,inner sep=0pt,minimum size=5.5pt,fill=tree},
  marknode/.style={circle,draw=tree,fill=white,text=tree,inner sep=0pt,
    minimum size=11.5pt,line width=.85pt,font=\footnotesize},
  bluevertex/.style={vertex,fill=tblue,minimum size=6.2pt},
  redvertex/.style={vertex,rectangle,fill=tred,minimum size=5.6pt},
  region/.style={preaction={draw=#1!48,line width=14pt},
    draw=#1!9,fill=#1!9,line width=12.8pt}]
\foreach \stage/\offset in {1/0,2/5.72,3/11.44}{
  \begin{scope}[xshift=\offset cm]
  \foreach \v/\x/\y in {
    root/0/0,
    a/-1.15/1,b/1.15/1,
    c/-1.72/2,d/-.32/2,e/1.45/2,
    f/-2.10/3,g/-1.34/3,h/-.32/3,i/.68/3,j/1.45/3,k/2.22/3,
    l/-1.88/4,m/-.66/4,n/.49/4,o/1.82/4,
    p/-2.22/5,q/-1.54/5,r/-.66/5,s/.16/5,t/.82/5,u/1.48/5,v/2.16/5}
    \coordinate (\v) at (\x,\y);
  \ifnum\stage=3
    \path[region=tblue] (root)--(a)--(b)--cycle
      (l)--(p)--(q)--cycle (m)--(r) (n)--(s)--(t)--cycle (o)--(u)--(v)--cycle;
    \path[region=tred] (c)--(f)--(g)--cycle (d)--(h) (e)--(i)--(k)--cycle;
  \else
    \draw[branch] (a)--(c) (a)--(d) (b)--(e) (f)--(l) (h)--(m) (h)--(n) (j)--(o);
  \fi
  \ifnum\stage=1
    \tikzset{even/.style={branch},odd/.style={branch}}
  \else
    \tikzset{even/.style={draw=tblue,line width=1.25pt},
             odd/.style={draw=tred,line width=1.25pt}}
  \fi
  \draw[even] (a)--(root)--(b) (p)--(l)--(q) (m)--(r) (s)--(n)--(t) (u)--(o)--(v);
  \draw[odd] (f)--(c)--(g) (d)--(h) (i)--(e)--(k) (e)--(j);
  \ifnum\stage=1
    \foreach \v in {a,b,f,g,h,i,j,k,p,q,r,s,t,u,v} \node[vertex] at (\v) {};
    \foreach \v/\idx in {root/0,c/1,d/1,e/1,l/2,m/2,n/2,o/2}
      \node[marknode] at (\v) {$\idx$};
  \else
    \foreach \v in {root,a,b,l,m,n,o,p,q,r,s,t,u,v} \node[bluevertex] at (\v) {};
    \foreach \v in {c,d,e,f,g,h,i,j,k} \node[redvertex] at (\v) {};
  \fi
  \end{scope}
}
\foreach \x in {2.86,8.58}
  \draw[->,tree!70,line width=.95pt,>=stealth] (\x-.35,2.5)--(\x+.35,2.5);
\node at (0,6.03) {(a) Place the marks};
\node at (5.72,6.03) {(b) Alternate colors};
\node at (11.44,6.03) {(c) Monochromatic components};
\end{tikzpicture}
\caption{Illustration for two colors for one tree. All edges have length one, $\rho=d_T$, and $t=1$. Since $q_T=d_T$, we mark the root and then every second vertex along each root path. A vertex is blue if its last mark has even index and red otherwise. Each shaded region is one monochromatic $1$-component.}\label{fig:tree-colors}
\end{figure}
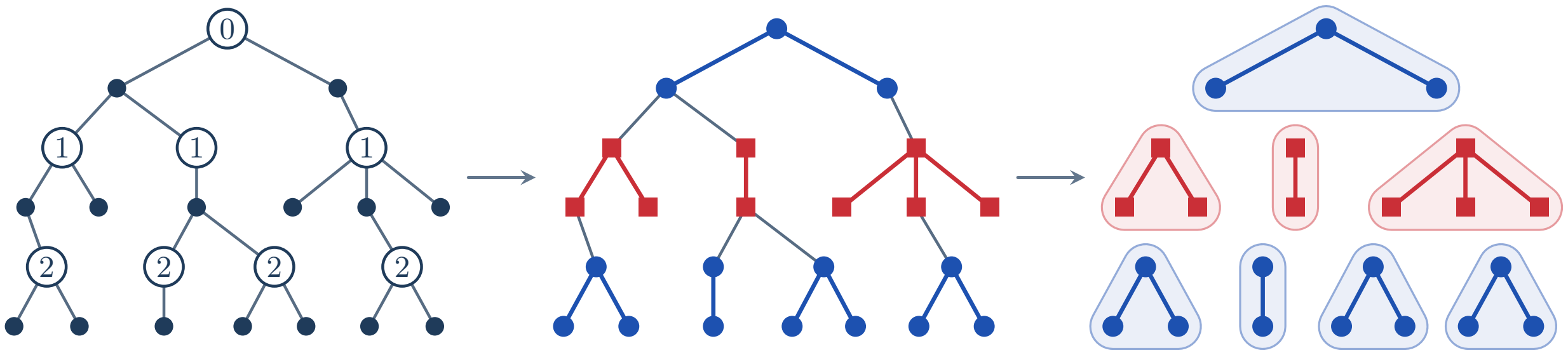

\paragraph{Assigning colors by induction on trees.}
For a general $k$-tree cover, we assign $k+1$ colors to the points via the inductive procedure described below.

For the first tree, we compute a $2$-coloring, fix one of the two colors, and assign it to the corresponding points. The points of the remaining color form the \emph{exceptional set} and are left to be colored using the remaining trees. Specifically, this set satisfies the property that every point $x$ in it has an uncolored witness $y$ with $\rho(x,y) \le w$ and $q_T(x,y) > u$ for every remaining tree $T$. We then color the points in the current exceptional set using the next tree, and proceed recursively.

Throughout the induction, we maintain the following invariant in the original metric $\rho$:
\begin{quote}
Every $w$-component of the exceptional set has diameter at most $u$.
\end{quote}
Initially, all exceptional sets are empty. Once all trees have been processed, every uncolored point serves as its own witness. Thus, the invariant for the final pair of scales $(u,w)$ allows us to assign all remaining points a single color.

Two main difficulties arise. First, removing a tree $T$ may enlarge the exceptional sets. To handle this, we maintain the invariant across consecutive pairs of well-separated scales, retaining only a subsequence of scales after each removal. For each new pair, we partition the exceptional set into red and blue classes. Because red components at finer scales cannot bridge distinct red components at coarser scales, all red points can share a single new color (\Cref{lem:union}), while the blue components preserve the invariant.

Second, short steps in $\rho$ may merge distinct monochromatic components in $q_T$. We address this by using the invariant at intermediate scales to refine the $2$-coloring one class at a time. If a monochromatic chain were to travel too far in $\rho$, we could extract a sequence of points along it such that each point is close to the witness of every subsequent point in some remaining tree. A Ramsey argument would then force one of these trees to place a point close to its own witness, yielding a contradiction (\Cref{lem:remove}).

\subsection*{Upper Bound}\label{sec:upper-overview}

\paragraph{The blocks-and-doors perspective.}
We can view a tree as a recursive structure composed of \emph{blocks} and \emph{doors}: at each level, the tree partitions the metric into several blocks (components) and then opens doors along their boundaries to connect them. Under this perspective, constructing a tree is equivalent to partitioning the metric into \emph{blocks} and selecting the corresponding \emph{doors}. We detail this framework below.

Since every euclidean space can be embedded to grids within constant factor \cite{LMSZ2026,bikeev2025treecoverssize2}, we consider the $d$-dimensional integer grid $[0, 3^h]^d \cap \mathbb{Z}^d$, where $h$ is decided by the original metric. We repeatedly trisect the grid, one axis at a time, and refer to the resulting closed boxes as \emph{blocks}. Points within the same block are connected inductively, whereas points in adjacent blocks are connected via different trees determined by their positions. Specifically, we associate each tree with a distinct color and assign a color to each corner. To connect two points of color $i$ in adjacent blocks, we seek a shared corner of color $i$ that both points can reach within their respective blocks in the tree of color $i$; we call this corner a \emph{door} for the two points. If the blocks have side length $s$ and each path to the door has length $O_d(s)$, we obtain a walk of length $O_d(s)$ between the two points. Consequently, it suffices to find adjacent blocks containing the two points whose side length $s$ is comparable to their distance, which bounds the distortion of the tree by $O_d(1)$. The difficulty to construct such a tree cover is to decide the color assignments of the doors.

\begin{figure}[!tp]
\captionsetup[subfigure]{skip=3pt,hypcap=true}
\centering
\tikzset{
  frame/.style={draw=black!52,line width=.52pt},
  bluepath/.style={draw=tblue,line width=1.55pt,line cap=round},
  added/.style={draw=black!66,line width=.62pt,dash pattern=on 2.2pt off 1.55pt},
  route/.style={draw=green!45!black,line width=2pt,line cap=round,line join=round},
  portal/.style={circle,fill=pathorange,draw=white,line width=.6pt,inner sep=0pt,minimum size=6.3pt}}
\newcommand{\trisections}[1]{%
  \fill[tblue!8] (0,0) rectangle (27,27);
  \ifnum#1=1
    \fill[pathorange!11] (9,0) rectangle (18,27);
  \else
    \foreach \x/\y in {0/9,9/0,9/18,18/9}
      \fill[pathorange!14] (\x,\y) rectangle +(9,9);
    \foreach \y in {9,18}{\draw[frame] (0,\y)--(27,\y);}
  \fi
  \draw[frame] (0,0) rectangle (27,27) (9,0)--(9,27) (18,0)--(18,27);
  \foreach \x in {0,9,18,27}{\node[below,font=\footnotesize,inner sep=2pt] at (\x,-.42) {$\x$};}
  \foreach \y in {0,27}{\node[left,font=\footnotesize,inner sep=2pt] at (-.4,\y) {$\y$};}
  \ifnum#1>1
    \foreach \y in {9,18}{\node[left,font=\footnotesize,inner sep=2pt] at (-.4,\y) {$\y$};}
  \fi}
\newcommand{\bluedoors}[1]{%
  \foreach \x in {9,18}{\node[portal] at (\x,0) {};}
  \ifnum#1>1
    \foreach \x in {0,18}{\foreach \y in {9,18}{\node[portal] at (\x,\y) {};}}
  \fi}
\newcommand{\doorpanel}[1]{%
 \begin{tikzpicture}[x=.162cm,y=.162cm]
  \trisections{#1}
  \draw[bluepath] (0,27)--(0,0)--(18,0);
  \ifnum#1=2
    \draw[bluepath] (18,0)--(18,18);
  \fi
  \foreach \y in {0,27}{\fill[tblue] (0,\y) circle(2.6pt);}
  \bluedoors{#1}
 \end{tikzpicture}}
\begin{subfigure}[t]{.32\linewidth}
  \centering\doorpanel{1}
  \caption{The vertical cuts open blue doors at $(9,0)$ and $(18,0)$.}
\end{subfigure}\hfill
\begin{subfigure}[t]{.32\linewidth}
  \centering\doorpanel{2}
  \caption{The horizontal cuts open four more blue doors at $x=0,18$.}
\end{subfigure}\hfill
\begin{subfigure}[t]{.32\linewidth}
\centering
\begin{tikzpicture}[x=.162cm,y=.162cm,frame/.style={draw=none},
  bluepath/.append style={line width=.68pt},
  added/.append style={line width=.38pt,dash pattern=on 1.0pt off .85pt},
  route/.append style={line width=1.6pt},portal/.append style={minimum size=6.3pt}]
  \trisections{2}
\foreach \q in {1,2,3,4,5,7,8,9,10,11,13,14,15,16,17,19,20,21,22,23,25,26,27}{\draw[added] (0,\q)--(1,\q);}
\foreach \q in {1,2,3,4,5,6,7,8,9,10,11,12,13,14,15,16,17,19,20,21,22,23,24,25,26,27}{\draw[added] (2,\q)--(3,\q);}
\foreach \q in {1,2,4,5,7,8,9,10,11,13,14,16,17,19,20,22,23,25,26,27}{\draw[added] (4,\q)--(5,\q);}
\foreach \q in {3,15,21}{\draw[added] (5,\q)--(7,\q);}
\foreach \q in {1,2,4,5,7,8,9,10,11,13,14,16,17,19,20,22,23,25,26,27}{\draw[added] (6,\q)--(7,\q);}
\foreach \q in {1,2,3,4,5,6,7,8,9,10,11,12,13,14,15,16,17,18,19,20,21,22,23,24,25,26,27}{\draw[added] (8,\q)--(9,\q);}
\foreach \q in {1,2,4,5,7,8,9,10,11,13,14,16,17,19,20,22,23,25,26,27}{\draw[added] (10,\q)--(11,\q);}
\foreach \q in {3,15,21}{\draw[added] (11,\q)--(13,\q);}
\foreach \q in {1,2,4,5,7,8,9,10,11,13,14,16,17,19,20,22,23,25,26,27}{\draw[added] (12,\q)--(13,\q);}
\foreach \q in {1,2,3,4,5,6,7,8,9,10,11,12,13,14,15,16,17,19,20,21,22,23,24,25,26,27}{\draw[added] (14,\q)--(15,\q);}
\foreach \q in {1,2,4,5,7,8,10,11,13,14,16,17,19,20,22,23,25,26,27}{\draw[added] (16,\q)--(17,\q);}
\foreach \q in {3,9,15,21}{\draw[added] (17,\q)--(19,\q);}
\foreach \q in {1,2,4,5,7,8,10,11,13,14,16,17,19,20,22,23,25,26,27}{\draw[added] (18,\q)--(19,\q);}
\foreach \q in {1,2,3,4,5,6,7,8,9,10,11,12,13,14,15,16,17,19,20,21,22,23,24,25,26,27}{\draw[added] (20,\q)--(21,\q);}
\foreach \q in {1,2,4,5,7,8,9,10,11,13,14,16,17,19,20,22,23,25,26,27}{\draw[added] (22,\q)--(23,\q);}
\foreach \q in {3,15,21}{\draw[added] (23,\q)--(25,\q);}
\foreach \q in {1,2,4,5,7,8,9,10,11,13,14,16,17,19,20,22,23,25,26,27}{\draw[added] (24,\q)--(25,\q);}
\foreach \q in {0,1,2,3,4,5,6,7,8,9,10,11,12,13,14,15,16,17,18,19,20,21,22,23,24,25,26,27}{\draw[added] (26,\q)--(27,\q);}
\foreach \q in {2,4,8,10,14,16,20,22,26}{\draw[added] (\q,2)--(\q,3);}
\foreach \q in {2,4,6,8,10,12,14,16,20,22,24,26}{\draw[added] (\q,8)--(\q,9);}
\foreach \q in {2,4,8,10,14,16,20,22,26}{\draw[added] (\q,14)--(\q,15);}
\foreach \q in {2,4,8,10,14,16,20,22,26}{\draw[added] (\q,20)--(\q,21);}
\foreach \q in {2,4,6,8,10,12,14,16,18,20,22,24,26}{\draw[added] (\q,26)--(\q,27);}
\foreach \q in {6,12,24}{\draw[bluepath] (0,\q)--(2,\q);}
\foreach \q in {18}{\draw[bluepath] (0,\q)--(8,\q);}
\foreach \q in {0}{\draw[bluepath] (0,\q)--(26,\q);}
\foreach \q in {6,12,24}{\draw[bluepath] (4,\q)--(8,\q);}
\foreach \q in {6,12,24}{\draw[bluepath] (10,\q)--(14,\q);}
\foreach \q in {18}{\draw[bluepath] (10,\q)--(26,\q);}
\foreach \q in {6,12,24}{\draw[bluepath] (16,\q)--(20,\q);}
\foreach \q in {6,12,24}{\draw[bluepath] (22,\q)--(26,\q);}
\foreach \q in {2,4,8,10,14,16,20,22,26}{\draw[bluepath] (\q,0)--(\q,2);}
\foreach \q in {6,12,24}{\draw[bluepath] (\q,0)--(\q,8);}
\foreach \q in {18}{\draw[bluepath] (\q,0)--(\q,26);}
\foreach \q in {0}{\draw[bluepath] (\q,0)--(\q,27);}
\foreach \q in {2,4,8,10,14,16,20,22,26}{\draw[bluepath] (\q,4)--(\q,8);}
\foreach \q in {2,4,8,10,14,16,20,22,26}{\draw[bluepath] (\q,10)--(\q,14);}
\foreach \q in {6,12,24}{\draw[bluepath] (\q,10)--(\q,26);}
\foreach \q in {2,4,8,10,14,16,20,22,26}{\draw[bluepath] (\q,16)--(\q,20);}
\foreach \q in {2,4,8,10,14,16,20,22,26}{\draw[bluepath] (\q,22)--(\q,26);}
  \foreach \x in {0,...,27}{\foreach \y in {0,...,27}{\fill[black!73] (\x,\y) circle(.35pt);}}
  \draw[route] (16,16)--(16,18)--(20,18)--(20,20);
  \foreach \j in {16,20}{\filldraw[fill=green!45!black,draw=white,line width=.5pt] (\j,\j) circle(2pt);}
  \bluedoors{2}
\end{tikzpicture}
\caption{Dashed edges complete the blue tree on the full grid.}\label{fig:completion}
\end{subfigure}
\caption{Orange dots mark the blue doors of the first round. The green path takes eight steps from $(16,16)$ to $(20,20)$ via $(18,18)$, where the central and upper right blocks meet.}\label{fig:blocks}
\end{figure}
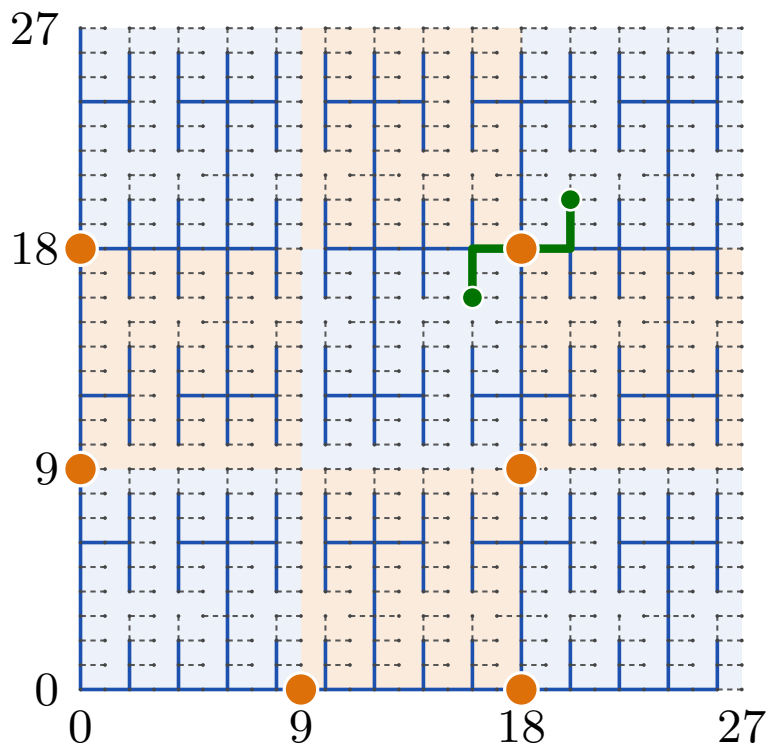

\paragraph{Two trees in the plane.}
We begin with the Euclidean plane as our initial example, providing an alternative to the rotated quadtree-based proofs in~\cite{LMSZ2026,bikeev2025treecoverssize2,CTX2026}.
We begin by drawing the vertical sides of the square, initializing the blue tree on the left and the red tree on the right. In each round, we trisect every square using vertical cuts followed by horizontal cuts, and label the lines alternately blue and red from left to right and from bottom to top. This divides the plane to several blocks.
Whenever two lines intersect, the crossing inherits the color of the line drawn first. Along each line, we connect consecutive corners whenever their colors agree. The two new corners on an existing side either subdivide an edge or attach as a branch at one endpoint (\Cref{fig:steps}). Finally, we attach each remaining grid point to both trees via paths of at most two grid edges. Each shared corner serves as a door for the tree of its color. For instance, wherever a new vertical cut intersects an older blue horizontal line, it opens a blue door even if the cut itself is red (\Cref{fig:blocks}).

We next show the proof sketch of constant stretch. Suppose two squares of side length $s$ share a blue door $z$. In each square, the two blue sides meet at a blue corner, while the opposite corner is red. Thus, at this level, every blue corner reaches $z$ along at most two sides. It therefore suffices to connect each blue point in a block to some blue corner of that block. We proceed by induction on the number of remaining trisections (\Cref{lem:interior}). When the block is sufficiently small, the path must be short. Otherwise, after the first trisection, the induction hypothesis yields a path to a blue corner of a child block containing the point. If this corner is new, we follow the trisected side to a blue corner of the parent block. Along each axis, these extensions incur a total cost of $O(s + s/3 + \cdots) = O(s)$. Regardless of which corners we reach in the two squares, both paths extend to $z$ as in~\eqref{eq:through-corners}, and the same holds for red. For any two points at distance $r$, we choose $s$ comparable to $r$ yet large enough that the two points and their attachments straddle at most one cut in each direction. Their containing squares then share a corner, and routing through this door in the tree of its color incurs a cost of $O(r)$, yielding constant distortion.

\begin{figure}[p]
\captionsetup[subfigure]{skip=3pt}
\centering
\newcommand{\gridpanel}[1]{%
\begin{tikzpicture}[x=.188cm,y=.188cm,
  dotB/.style={circle,fill=tblue,inner sep=0pt,minimum size=5.5pt,draw=white,line width=.4pt},
  dotR/.style={rectangle,fill=tred,inner sep=0pt,minimum size=5pt,draw=white,line width=.4pt},
  bluepath/.style={draw=tblue,line width=1.55pt,line cap=round},
  redpath/.style={draw=tred,line width=1.55pt,line cap=round},
  newgrid/.style={dash pattern=on 2.1pt off 1.95pt,line width=.5pt}]
  \path[use as bounding box] (-2.6,-2.1) rectangle (29,29);
  \draw[step=1,black!14,line width=.22pt] (0,0) grid (27,27);
  \foreach \j in {0,9,18,27}{
    \node[below,font=\footnotesize] at (\j,-.32) {$\j$};
    \node[left,font=\footnotesize] at (-.28,\j) {$\j$};}
  \node[font=\small] at (29.55,-1.35) {$x$};
  \node[font=\small] at (-1.35,29.25) {$y$};
  \ifnum#1=1
    \foreach \x/\col in {9/tred,18/tblue}{\draw[newgrid,\col!68] (\x,0)--(\x,27);}
  \fi
  \ifnum#1=2
    \foreach \y/\col in {9/tred,18/tblue}{\draw[newgrid,\col!68] (0,\y)--(27,\y);}
  \fi
  \ifnum#1=3
    \foreach \x/\col in {3/tred,6/tblue,12/tblue,15/tred,21/tred,24/tblue}{
      \draw[newgrid,\col!68] (\x,0)--(\x,27);
      \node[below,font=\footnotesize] at (\x,-.32) {$\x$};}
  \fi
  \draw[bluepath] (0,0)--(0,27);
  \draw[redpath] (27,0)--(27,27);
  \ifnum#1>0
    \draw[bluepath] (0,0)--(18,0);
    \draw[redpath] (9,27)--(27,27);
  \fi
  \ifnum#1>1
    \draw[bluepath] (18,0)--(18,18);
    \draw[redpath] (9,9)--(9,27);
  \fi
  \ifnum#1=3
    \draw[bluepath] (18,0)--(24,0) (0,18)--(6,18) (12,18)--(24,18);
    \draw[redpath] (3,27)--(9,27) (3,9)--(15,9) (21,9)--(27,9);
  \fi
  \foreach \y in {0,27}{\node[dotB] at (0,\y) {};\node[dotR] at (27,\y) {};}
  \ifnum#1>0
    \foreach \x in {9,18}{\node[dotB] at (\x,0) {};\node[dotR] at (\x,27) {};}
  \fi
  \ifnum#1>1
    \foreach \y in {9,18}{
      \foreach \x in {0,18}{\node[dotB] at (\x,\y) {};}
      \foreach \x in {9,27}{\node[dotR] at (\x,\y) {};}}
  \fi
  \ifnum#1=3
    \foreach \x in {3,6,12,15,21,24}{
      \foreach \y in {0,18}{\node[dotB] at (\x,\y) {};}
      \foreach \y in {9,27}{\node[dotR] at (\x,\y) {};}}
  \fi
\end{tikzpicture}}
\begin{subfigure}[t]{.48\linewidth}
 \centering\gridpanel{0}
 \caption{The left and right sides form the initial blue and red trees, respectively.}
\end{subfigure}\hfill
\begin{subfigure}[t]{.48\linewidth}
 \centering\gridpanel{1}
 \caption{The cuts at $x=9,18$ meet the blue bottom side and the red top side.}
\end{subfigure}

\medskip
\begin{subfigure}[t]{.48\linewidth}
 \centering\gridpanel{2}
 \caption{The cuts at $y=9,18$ meet blue columns at $x=0,18$ and red columns at $x=9,27$.}
\end{subfigure}\hfill
\begin{subfigure}[t]{.48\linewidth}
 \centering\gridpanel{3}
 \caption{The next six vertical cuts meet blue rows at $y=0,18$ and red rows at $y=9,27$.}
\end{subfigure}
\caption{The first three steps on the $28\times 28$ grid. Dashed lines show the new cuts. Solid segments join consecutive corners of the same color, shown as blue circles or red squares.}\label{fig:steps}
\end{figure}
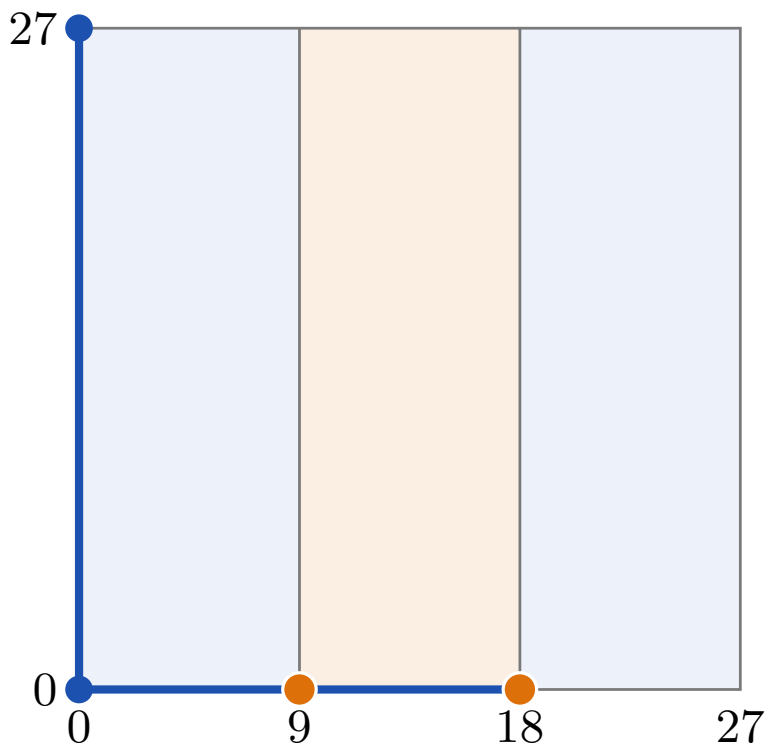

\paragraph{What changes in higher dimensions?}
In the plane, we ignore the line drawn last when coloring a crossing. In $d$ dimensions, we analogously omit the coordinate introduced last and color each vertex by the number of odd coordinates among the remaining $d-1$ coordinates. This yields $d$ colors, $0,\ldots,d-1$. Along each trisected edge, both new corners share the color of at least one endpoint, whereas in every other direction, adjacent new corners receive distinct colors. Consequently, connecting adjacent corners of the same color only subdivides existing edges or attaches branches, yielding a forest for each color (\Cref{lem:forest}). We then extend each forest to a spanning tree by attaching every remaining vertex within $d$ grid steps (\Cref{lem:complete}).

Two adjacent blocks may share only a single corner $u$. While $u$ always serves as a door for points of its color in the plane, this property fails in three or higher dimensions. After one round on $[0,3]^3$, the corners $u=(1,2,1)$ and $v=(2,1,1)$ lie on the same face of the central block and both have color $1$ (\Cref{fig:split}), yet they belong to distinct components of the forest and remain disconnected under every subsequent refinement.

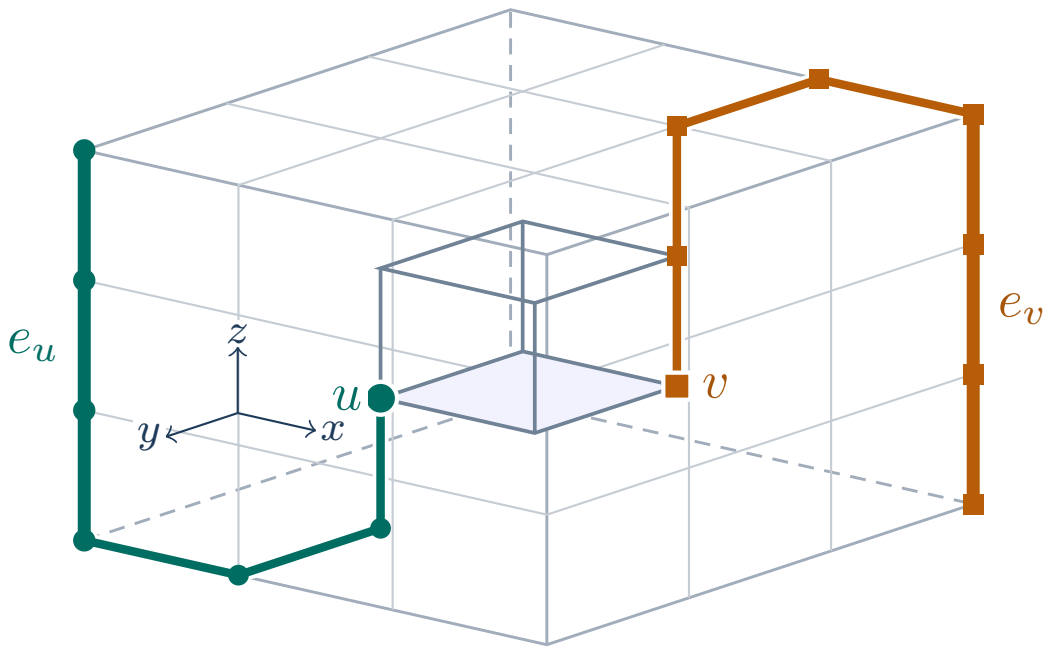
\begin{minipage}{\linewidth}
\captionsetup{type=figure,font=small}
\centering
\begin{minipage}[c]{.445\linewidth}
\centering
\begin{tikzpicture}[x={(1.02cm,-.23cm)},y={(-.94cm,-.31cm)},z={(0cm,.86cm)},font=\small,
  cage/.style={line width=.55pt,draw=tree!42},
  rib/.style={line width=.7pt,draw=tree!64},
  branch/.style={line width=1.6pt,line cap=round,line join=round,preaction={draw=white,line width=3pt}},
  every node/.style={outer sep=0pt}]
  \draw[cage,densely dashed] (0,3,0)--(0,0,0)--(3,0,0) (0,0,0)--(0,0,3);
  \draw[cage] (0,3,0)--(3,3,0)--(3,0,0) (3,3,0)--(3,3,3)
    (0,3,3)--(0,0,3)--(3,0,3)--(3,3,3)--cycle;
  \foreach \t in {1,2}{
    \draw[tree!26,thin] (0,3,\t)--(3,3,\t)--(3,0,\t)
      (0,\t,3)--(3,\t,3)--(3,\t,0) (\t,0,3)--(\t,3,3)--(\t,3,0);
  }
  \fill[blue!5] (1,2,1)--(1,1,1)--(2,1,1)--(2,2,1)--cycle;
  \draw[rib] (1,2,1)--(1,1,1)--(2,1,1)--(2,2,1)--cycle
    (1,2,2)--(1,1,2)--(2,1,2)--(2,2,2)--cycle;
  \foreach \a in {1,2}{\foreach \b in {1,2}{\draw[rib] (\a,\b,1)--(\a,\b,2);}}
  \draw[branch,segment,line width=2.45pt] (0,3,0)--(0,3,3);
  \draw[branch,pathorange!83!black,line width=2.45pt] (3,0,0)--(3,0,3);
  \draw[branch,segment] (1,2,1)--(1,2,0)--(1,3,0)--(0,3,0);
  \draw[branch,pathorange!83!black] (2,1,1)--(2,1,3)--(2,0,3)--(3,0,3);
  \foreach \j in {0,1,2,3}{
    \fill[segment] (0,3,\j) circle(2.1pt);
    \node[inner sep=1.95pt,fill=pathorange!83!black] at (3,0,\j) {};
  }
  \foreach \p in {(1,2,0),(1,3,0)}{\fill[segment] \p circle(1.95pt);}
  \foreach \p in {(2,1,2),(2,1,3),(2,0,3)}{\node[inner sep=1.85pt,fill=pathorange!83!black] at \p {};}
  \filldraw[fill=segment,draw=white,line width=.8pt] (1,2,1) circle(3.1pt)
    node[left=2.5pt,text=segment,fill=white,inner sep=1pt] {$u$};
  \node[inner sep=2.55pt,draw=white,line width=.8pt,fill=pathorange!83!black] at (2,1,1) {};
  \node[right=3.7pt,text=pathorange!75!black,fill=white,inner sep=1pt] at (2,1,1) {$v$};
  \node[left=1pt,text=segment] at (0,3,1.5) {$e_u$};
  \node[right=1pt,text=pathorange!75!black] at (3,0,1.5) {$e_v$};
  \begin{scope}[shift={(0,1.92,.59)},font=\scriptsize]
    \draw[->,tree] (0,0,0)--(.51,0,0) node[right,inner sep=.8pt,fill=white] {$x$};
    \draw[->,tree] (0,0,0)--(0,.51,0) node[left,inner sep=.8pt,fill=white] {$y$};
    \draw[->,tree] (0,0,0)--(0,0,.51) node[above,inner sep=.8pt,fill=white] {$z$};
  \end{scope}
\end{tikzpicture}
\end{minipage}\hfill
\begin{minipage}[c]{.54\linewidth}
\small
\textcolor{segment}{\textbf{From $u$ to $e_u=\{(0,3,z):0\le z\le3\}$}}
\[
 u\to(1,2,0)\to(1,3,0)\to(0,3,0)
\]
\textcolor{pathorange!75!black}{\textbf{From $v$ to $e_v=\{(3,0,z):0\le z\le3\}$}}
\[
 v\to(2,1,3)\to(2,0,3)\to(3,0,3)
\]
The first segment from $v$ passes through $(2,1,2)$.
\end{minipage}
\caption{Circles and squares distinguish the two components of color $1$ meeting the shaded face.}\label{fig:split}
\end{minipage}

We therefore allow the door to reside at an earlier level. Consider all blocks of side length $s$ incident to $u$. By looking back only $O_d(1)$ rounds, their ancestors still have side length $O_d(s)$. We select a common corner $z$ of these ancestors, whose color $i$ may differ from that of $u$. The key step is to connect \emph{every} current corner of color $i$ to $z$ within its corresponding ancestor at cost $O_d(s)$ (\Cref{lem:uniform}).

We then show that the points in adjacent blocks can reach a common door in the given rounds. If all such blocks share a single ancestor at the coarsest level considered, its all-even corner suffices. Otherwise, we track the grid intervals containing $u_j$ along each axis $j$. We identify a range of rounds during which these intervals retain a common endpoint along some axes and repeatedly replace both endpoints along the others. Forming $z$ by taking the common endpoint on each \emph{fixed} axis and the even endpoint on each \emph{free} axis gives the desired corner (\Cref{lem:corner}).

Finally, we show each corner can reach the required corner and complete the induction proof. Within each ancestor, every corner of color $i$ that agrees with $z$ on all fixed axes lies at most one edge away from $z$. At each trisection, a new corner can reach $z$ via any endpoint of the same color that is already connected to $z$. Any corner of color $i$ that still lacks such a path must differ from $z$ on some fixed axis and have a coordinate of opposite parity on another axis. As we refine, this second axis is forced to shift closer to the first in the cyclic order of cuts (\Cref{sec:order}). By the current level, all required corners reach $z$, and the block recursion extends this bound to all interior points of color $i$.

\section{Preliminaries}\label{sec:preliminaries}

Write $[k]=\{1,\ldots,k\}$. Let $(X,\rho)$ be a nonempty metric space. We write
\[ B_X(x,r)=\{y\in X:\rho(x,y)\le r\},\qquad
N_r(U)=\bigcup_{x\in U} B_X(x,r) \] for the closed ball centered at $x$ and the $r$-neighborhood of $U\subseteq X$, respectively.
The diameter $\diam_\rho U$ is the supremum of the distances between points of $U$.
We omit the subscript when the metric is clear.



\begin{definition}[Sparse partition cover, cf.~{\cite{Filtser2025}}]\label{def:partition}
A \emph{$k$-sparse partition cover} of a finite metric space $(X,\rho)$ at radius $r>0$ consists of $k$ partitions $\mathcal P_1,\ldots,\mathcal P_k$ of $X$ such that for every $x\in X$,
\[
 B_X(x,r)\subseteq \mathcal P_i(x)\qquad\text{for some }i\in[k],
\]
where $\mathcal P_i(x)$ is the part containing $x$. We measure the diameter of each part in $\rho$.
\end{definition}

\begin{definition}[Chains and components, cf.~{\cite{BDLM2008}}]\label{def:chains}
For a metric $\sigma$ and $t>0$, a \emph{$t$-chain} in $U$ is a finite sequence of points of $U$ with consecutive $\sigma$-distances at most $t$. The \emph{$t$-components} of $U$ in $\sigma$ are the equivalence classes under connection by such chains.
\end{definition}

Unless otherwise stated, we use the same metric for the steps of a chain and for the diameter of a component.

\begin{theorem}[Steiner point removal, Gupta~{\cite{gupta2001steiner}}]\label{lem:steiner}
Let $T$ be a finite tree with positive edge lengths and let $X\subseteq V(T)$ be nonempty. There is a weighted tree $T'$ on $X$ such that
\[
 \dist_T(x,y)\le \dist_{T'}(x,y)\le 8\dist_T(x,y)\qquad(x,y\in X).
\]
\end{theorem}

For trees with nonnegative edge lengths we first contract every zero-length edge. When the tree dominates a metric on $X$, every contracted vertex contains at most one point of $X$.

\begin{theorem}[Multicolor Ramsey bound, Greenwood and Gleason~{\cite{GG1955}}]\label{thm:ramsey}
For every integer $p\ge1$, every coloring of the edges of a complete graph on $m_p+1$ vertices with at most $p$ colors contains a monochromatic triangle, where $m_0=1$ and $m_p=1+p\,m_{p-1}$.
\end{theorem}

In the notation of Greenwood and Gleason, $t_p$ is the least number of vertices that forces such a triangle. Their bound $t_{p+1}\le(p+1)(t_p-1)+2$ with $t_1=3$ gives $t_p-1\le m_p$ in~\eqref{eq:exponent}.

\section{The Lower Bound}\label{sec:lower}

We show that $k$ trees of stretch $\alpha$ on a finite metric space give $k+1$ partitions at every radius $r>0$. Each $r$-ball lies in a part of some partition, and all parts have diameter $O_{k,\alpha}(r)$. A uniform bound of this form over all finite subsets of $\R^d$ requires at least $d+1$ partitions. Thus $k\ge d$.

By \Cref{def:partition}, the parts of a $k$-sparse partition cover form a $k$-sparse neighborhood cover since each point belongs to one part of each partition. Hence the conversion in \Cref{thm:cover} also gives $\scov(X)\le\tc(X)+1$. We use the component formulation of Assouad--Nagata dimension~\cite{BDLM2008}. For a single radius we need the following variant of the construction in~\cite{LPTT2026}.

\begin{lemma}[From colors to partitions]\label{lem:colors-partitions}
Let $r>0$. Suppose a finite metric space $X$ has a $k$-coloring in which each monochromatic $2r$-component has diameter at most $D$. Then $X$ has a $k$-sparse partition cover at radius $r$ with maximum part diameter at most $D+2r$.
\end{lemma}

\begin{proof}
For each color, take the closed $r$-neighborhoods of its $2r$-components. If two of these neighborhoods intersect, their components have points at distance at most $2r$ and hence coincide. Add each point outside the neighborhoods as a singleton to complete the partition. For every $x$, the neighborhood of its own component contains $B_X(x,r)$ and has diameter at most $D+2r$.
\end{proof}

We first give a two-coloring for a single tree in \Cref{sec:tree}. In \Cref{sec:deletion} we remove the trees one at a time, using one color per tree and a final color for the remaining points. We prove the Euclidean lower bound in \Cref{sec:obstruction} and relate tree covers to hierarchies and dimension in \Cref{sec:parameters}.

\subsection{Diameter Distance and a Two-Coloring}\label{sec:tree}

Fix an $(\alpha,k)$-Steiner tree cover of a finite metric space $(X,\rho)$. In each tree, contract the zero-length edges. Since each tree dominates $\rho$, no two distinct terminals are identified. Apply Gupta's Steiner point removal theorem (\Cref{lem:steiner}) to each tree. The resulting trees $T_1,\ldots,T_k$ have vertex set $X$ and satisfy
\begin{equation}\label{eq:after-removal}
 \rho(x,y)\le\min_{j\in[k]}\dist_{T_j}(x,y)\le 8\alpha\rho(x,y)
 \qquad(x,y\in X).
\end{equation}

Consider one of these trees $T$. To bound the diameter of a component, we need to control how far apart two vertices on a path can be in $\rho$. We use the discrete version of the diameter distance of Bonk and Meyer~\cite{BM2020}.

\begin{definition}[Diameter distance]\label{def:path-metric}
Let $[x,y]_T$ be the set of vertices on the path from $x$ to $y$ in $T$. The \emph{diameter distance} of $T$ is
\[
 q_T(x,y)=\diam_\rho [x,y]_T.
\]
Write $q=q_T$ when the tree is clear.
\end{definition}

The function $q$ is a metric. Indeed, $[x,y]_T$ is contained in $[x,z]_T\cup[z,y]_T$, and the two paths meet at $z$, giving the triangle inequality. Moreover,
\[
 \rho(x,y)\le q(x,y)\le\dist_T(x,y).
\]
The first inequality uses the endpoints. For the second, any two vertices of $[x,y]_T$ are at $\rho$-distance at most the length of the subpath between them. In particular, diameter distance is nonincreasing under taking subpaths.

\begin{lemma}[Transferring components to the diameter distance]\label{lem:path-metric}
Let $W\subseteq X$ and $t>0$. If the $t$-components of $W$ in $\rho$ have diameter at most $D$, then the $t$-components of $W$ in $q$ have diameter at most $D+2t$.
\end{lemma}

\begin{proof}
Let $x=x_0,\ldots,x_\ell=y$ be a $t$-chain in $W$ in $q$, with $x\ne y$. Since $\rho\le q$, the chain lies in one $t$-component of $W$ in $\rho$. The paths $[x_i,x_{i+1}]_T$ form a connected subgraph containing $x,y$, so they cover $[x,y]_T$.

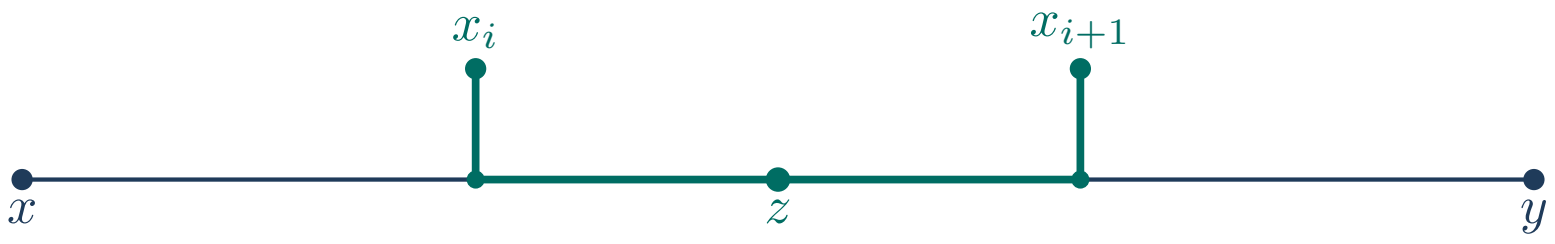
\begin{center}
\begin{tikzpicture}[x=1cm,y=0.78cm,font=\small]
  \draw[tree,thick] (0,0)--(10,0);
  \draw[segment,line width=1.45pt,line join=round] (3,0.94)--(3,0)--(7,0)--(7,0.94);
  \foreach \x/\lab in {0/x,10/y}
    \fill[tree] (\x,0) circle(2pt) node[below] {$\lab$};
  \foreach \x in {3,7} \fill[segment] (\x,0) circle(1.7pt);
  \fill[segment] (5,0) circle(2.3pt) node[below] {$z$};
  \fill[segment] (3,0.94) circle(2pt) node[above] {$x_i$};
  \fill[segment] (7,0.94) circle(2pt) node[above] {$x_{i+1}$};
\end{tikzpicture}
\end{center}
Thus each vertex $z\in[x,y]_T$ lies on some $[x_i,x_{i+1}]_T$ and satisfies
$\rho(z,x_i)\le q(x_i,x_{i+1})\le t$. Any two vertices of $[x,y]_T$ are therefore at $\rho$-distance at most $D+2t$. This gives $q(x,y)\le D+2t$.
\end{proof}

\begin{lemma}[Two colors for the diameter distance]\label{lem:tree}
For every $t>0$, there is a two-coloring of $X$ in which every monochromatic $t$-component in $q$ has diameter at most $6t$ in $q$.
\end{lemma}

\begin{proof}
Delete all edges whose endpoints have $q$-distance greater than $t$. If $q(x,y)\le t$, every edge of $[x,y]_T$ survives by the subpath property. Root each remaining tree and mark its root with index $0$. On each root path, place the next mark at the first vertex at $q$-distance greater than $t$ from the preceding mark. Give it the next index. Its parent is within $q$-distance $t$ of the preceding mark by the marking rule and of the new mark by the edge deletion rule. Hence consecutive marks have $q$-distance at most $2t$.

Color each vertex by the parity of the index of the last mark on its root path. Suppose $q(x,y)\le t$. Beyond the common prefix of the two root paths, each path contains at most one mark. Otherwise $[x,y]_T$ would contain two consecutive marks at $q$-distance greater than $t$. Thus the last indices differ by at most one. If $x$ and $y$ have the same color, the indices agree.

For a common index $a>0$, the mark of index $a-1$ lies on the common prefix. Along a monochromatic $t$-chain this mark is fixed, and every point is within $q$-distance $2t+t=3t$ of it. For index $0$, every point is within $q$-distance $t$ of the root. In both cases the diameter is at most $6t$.
\end{proof}

\subsection{From Tree Covers to Sparse Partition Covers}\label{sec:deletion}

Write $q_j=q_{T_j}$ for the diameter distances in \Cref{sec:tree}. We fix these metrics on $X$ throughout the proof, even when we color some points and restrict attention to the uncolored ones. Unless otherwise stated, distances and diameters are measured in $\rho$.

Let $Y\subseteq X$ be the set of uncolored points and let $J\subseteq[k]$ index the remaining trees. Given two scales $u>w$, we ask whether each pair in $Y$ at distance at most $w$ has diameter distance at most $u$ in some remaining tree. We keep track of the endpoints of the pairs for which this fails.

\begin{definition}[Exceptional set]\label{def:exceptional}
For $u>w>0$, define the \emph{exceptional set}
\[
  E_J^Y(u,w)=
  \{x\in Y:\ \exists\,y\in Y,\ \rho(x,y)\le w
       \text{ and }q_j(x,y)>u\text{ for every }j\in J\}.
\]
We call such a point $y$ a \emph{witness} for $x$. We allow $x=y$.
\end{definition}

We maintain a decreasing list of positive scales, each at least $100$ times the next. We call the interval between consecutive scales a \emph{gap}. Our invariant is that for every consecutive pair $u>w$,
\begin{equation}\label{eq:invariant}
  \text{every $w$-component of $E_J^Y(u,w)$ in $\rho$ has diameter at most $u$.}
\end{equation}
The invariant also holds on every subsequence. Indeed, for fixed $u$, decreasing $w$ can only shrink the exceptional set and shorten the allowed steps.

Initially $Y=X$ and $J=[k]$. By~\eqref{eq:after-removal}, all exceptional sets are empty if $u\ge 8\alpha w$ for each gap. At the other extreme, when $J=\varnothing$, every point is its own witness, so $E_J^Y(u,w)=Y$. The invariant then bounds the components of the entire uncolored set. Our goal is to maintain~\eqref{eq:invariant} while removing one tree and using only one new color at each step.

\paragraph{Combining sets at different scales.}
Removing a tree may create new exceptional points at several scales. We will give one color to a union of sets chosen at these scales. The sets may overlap.

\begin{lemma}[A union over separated scales]\label{lem:union}
Let $S_1,\ldots,S_n$ be subsets of a metric space, where $n\ge1$. Suppose that the $t_i$-components of $S_i$ have diameter at most $b_i$ and that
\[
   0<t_i\le b_i\quad (1\le i\le n),\qquad
   b_{i+1}\le t_i/8\quad (1\le i<n).
\]
Then the $t_n$-components of $\bigcup_{i=1}^n S_i$ have diameter at most $2b_1$.
\end{lemma}

\begin{proof}
We prove by induction from $i=n$ down to $1$ that every $t_n$-chain in $S_i\cup\cdots\cup S_n$ has endpoints at distance at most $2b_i$. The claim holds for $i=n$. Fix $i<n$ and recall that $t_n\le b_{i+1}\le t_i/8$. If the chain avoids $S_i$, the claim follows by induction.

Otherwise, consider two consecutive visits to $S_i$. The intervening points, if any, form a $t_n$-chain in $S_{i+1}\cup\cdots\cup S_n$. By induction the distance between the two visits is at most
\[
  t_n+2b_{i+1}+t_n\le t_i.
\]
Thus all visits lie in one $t_i$-component of $S_i$. Applying induction to the portions before the first visit and after the last, each endpoint is within $2b_{i+1}+t_n\le 3t_i/8$ of the corresponding visit. The endpoints are therefore at distance at most $b_i+3t_i/4\le 2b_i$.
\end{proof}

\paragraph{Pairs of exceptional points and their witnesses.}
After removing a tree, let $I$ index the trees that remain. Fix a witness for each exceptional point at scales $U>V$. In the proof below, a long chain would yield many points, each close to every later point's witness in the diameter distance of some remaining tree. The tree may depend on the pair of indices. Put
\begin{equation}\label{eq:exponent}
 m_0=1,\qquad m_p=1+p\,m_{p-1}\quad(p\ge1).
\end{equation}

\begin{lemma}[A bound on witness pairs]\label{lem:pairs}
Let $x_1,\ldots,x_\ell\in E_I^Y(U,V)$ have witnesses $y_1,\ldots,y_\ell$, respectively. If for every $i<j$ there is an $s\in I$ such that $q_s(x_i,y_j)\le U/3$, then $\ell\le m_k$.
\end{lemma}

\begin{proof}
If $I=\varnothing$, there cannot be two indices. Otherwise color the edge $ij$, $i<j$, by any such $s\in I$. If $\ell>m_k$, the multicolor Ramsey bound in \Cref{thm:ramsey} gives a triangle $i<j<a$ of one color $s$. Its three edges give
\[
 q_s(x_j,y_j)
 \le q_s(x_j,y_a)+q_s(y_a,x_i)+q_s(x_i,y_j)
 \le U,
\]
contradicting the choice of $y_j$.
\end{proof}

\paragraph{Removing one tree.}
To remove one tree, we will shorten the list of scales. Put
\[
 m=m_k,\qquad P=4m+1,\qquad \Lambda_k=P^{2k}.
\]
The next lemma splits the exceptional set for each new gap into two classes. We will color one class and use the bound on the other to maintain~\eqref{eq:invariant}.

\begin{lemma}[Two colors in the original metric]\label{lem:remove}
Suppose that \eqref{eq:invariant} holds. Let $I$ be obtained from $J$ by removing one index. If two scales $U>V$ on the list are separated by $P^2$ gaps, then $E_I^Y(U,V)$ admits a two-coloring in which every monochromatic $V$-component in $\rho$ has diameter at most $U/50$.
\end{lemma}

We first prove the conversion theorem assuming \Cref{lem:remove}. Each removal divides the number of gaps by $P^2$, so starting with $\Lambda_k$ gaps leaves one gap after $k$ removals.

\begin{theorem}[From trees to sparse partition covers]\label{thm:cover}
Let $(X,\rho)$ be a nonempty finite metric space with an $(\alpha,k)$-Steiner tree cover. For every $r>0$, there is a $(k+1)$-sparse partition cover of $X$ at radius $r$ with maximum part diameter at most
\begin{equation}\label{eq:conversion-bound}
  \bigl(2(100\alpha)^{\Lambda_k}+2\bigr)r.
\end{equation}
\end{theorem}

\begin{proof}
Start with $Y=X$, $J=[k]$ and the list $t_0,\ldots,t_{\Lambda_k}$ given by
\[
  t_{\Lambda_k}=2r,\qquad t_i=100\alpha\,t_{i+1}
  \quad (0\le i<\Lambda_k).
\]
For every $x,y$ with $\rho(x,y)\le t_{i+1}$, some $j\in[k]$ satisfies
\[
 q_j(x,y)\le \dist_{T_j}(x,y)\le 8\alpha t_{i+1}\le t_i
\]
by~\eqref{eq:after-removal}. Thus all the exceptional sets in~\eqref{eq:invariant} are empty.

\paragraph{One new color.}
Remove one index from $J$ to obtain $I$. Keep the scales at positions $0,P^2,2P^2,\ldots$ in the current list, numbering from $0$. This keeps both $t_0$ and $2r$. For each consecutive pair $U>V$ of retained scales, apply \Cref{lem:remove} to write
\[
  E_I^Y(U,V)=R_{U,V}\sqcup B_{U,V}.
\]
Call the two classes red and blue. All these choices use the same set $Y$. A point may be red for one pair of scales and blue for another.

Give the union of all the red sets one new color. Apply \Cref{lem:union} to these sets in decreasing order of scale. For the pair $U>V$, the step is $V$ and the diameter bound is $U/50\ge V$. The next diameter bound is $V/50\le V/8$. Since the last step is $2r$, each $2r$-component of the new color has diameter at most $2t_0/50$.

Let $Y'$ be the set left after removing all the red points. Any witness in $Y'$ was also a witness in $Y$. Hence for each retained pair,
\[
 E_I^{Y'}(U,V)\subseteq E_I^Y(U,V)\setminus R_{U,V}
     \subseteq B_{U,V}.
\]
The bound on the blue components gives~\eqref{eq:invariant} for $Y'$, $I$ and the shorter list. Thus one new color suffices for the entire list.

\paragraph{The last color.}
After $k$ removals the only gap has endpoints $t_0$ and $2r$. Since $E_{\varnothing}^Y(t_0,2r)=Y$, the invariant bounds the diameter of each $2r$-component of $Y$ by $t_0$. Give $Y$ the last color. We have used at most $k+1$ colors, and \Cref{lem:colors-partitions} gives the required partitions with maximum part diameter at most
\[
 t_0+2r=\bigl(2(100\alpha)^{\Lambda_k}+2\bigr)r.\qedhere
\]
\end{proof}

\begin{proof}[Proof of \Cref{lem:remove}]
Let $q$ be the diameter distance of the tree we remove. Fix $F=E_I^Y(U,V)$.
For each $x\in F$, fix a witness $y_x\in Y$, so that
\begin{equation}\label{eq:witness}
  \rho(x,y_x)\le V,\qquad q_j(x,y_x)>U\quad(j\in I).
\end{equation}
We keep $F$ and these witnesses fixed throughout the proof.

For any two scales $u>w$ on the list, \Cref{lem:tree}
gives a two-coloring of $X$ whose restriction to $F$ has monochromatic $w$-components of
diameter at most $6w\le u$ in $q$. A short step in $\rho$ can join
different $w$-components in $q$. We will use the witnesses to bound
how far a chain of such steps can go.

We change the metric for one color at a time. On each block of $P$ gaps we obtain a two-coloring with small components in $\rho$ for one class and in $q$ for the other. Using the endpoints of $P$ such blocks, we change the second metric to $\rho$ as well. The color classes may change in both steps.

\paragraph{Changing one metric.}
Fix $\sigma\in\{q,\rho\}$. Take a subsequence of the list of the form
\[
 H,\quad u_1,w_1,a_1,b_1,\quad\ldots,\quad
 u_m,w_m,a_m,b_m,\quad h.
\]
Here $U\ge H>h\ge V$. Write $u_{m+1}=h$. Suppose that for each
$i\in\{1,\ldots,m\}$ we have a partition
$F=A_i\sqcup B_i$ such that the $w_i$-components of $A_i$ in $q$ and
those of $B_i$ in $\sigma$ have diameter at most $u_i$. Our goal is
a partition $F=A\sqcup B$ in which the $h$-components of $A$ in $\rho$
and those of $B$ in $\sigma$ have diameter at most $H/50$.

We put the points of $F$ that are exceptional for the old index set
$J$ at any of the scales $(a_i,b_i)$ into the second class. More
precisely, let
\[
 E_i=E_J^Y(a_i,b_i),\qquad
 B=F\cap\bigcup_{i=1}^{m}(B_i\cup E_i),\qquad A=F\setminus B.
\]
Thus every $x\in A$ belongs to each $A_i$ and is outside every $E_i$. The latter fact will force $q(x,y_x)\le a_i$ for every $i$.

\paragraph{Bounding the components of $B$.}
By \eqref{eq:invariant}, the $b_i$-components of $E_i$ in $\rho$ have
diameter at most $a_i$. By \Cref{lem:path-metric},
the $b_i$-components of $E_i$ in $q$ have diameter at most $a_i+2b_i$.
Thus we may use the bound $2a_i$ for either choice of $\sigma$.
Apply \Cref{lem:union} in $\sigma$ to the sets
\[
  B_1,E_1,\ldots,B_m,E_m.
\]
The successive step sizes are $w_1,b_1,\ldots,w_m,b_m$, and the
diameter bounds are $u_1,2a_1,\ldots,u_m,2a_m$. The required inequalities
follow from $2a_i\le w_i/8$ and $u_{i+1}\le b_i/8$. Since $h\le b_m$,
every $h$-component of $B$ in $\sigma$ has diameter at most $2u_1\le H/50$.

\paragraph{A step between different components.}
Fix $i\in[m]$. For every $z\in A$, we have $z\notin E_i$ and
$\rho(z,y_z)\le V\le b_i$. Thus at least one of the metrics indexed by
$J$ gives distance at most $a_i$ between $z$ and $y_z$. By
\eqref{eq:witness}, all metrics indexed by $I$ give distance greater
than $U$. The only possibility is
\[
    q(z,y_z)\le a_i.
\]
Now suppose $x,z\in A$ lie in different $w_i$-components of $A_i$ in
$q$ and $\rho(x,z)\le 4u_{i+1}$. Then $q(x,z)>w_i$. Since $w_i\ge100a_i$ and $V\le u_{i+1}\le b_i/100$, we have
\begin{align*}
 q(x,y_z)&>w_i-a_i>a_i,\\
 \rho(x,y_z)&\le 4u_{i+1}+V<b_i.
\end{align*}
Since $x\notin E_i$, one of the old metrics must give distance at most
$a_i$ between $x$ and $y_z$. This time $q$ cannot do so. We conclude
that
\begin{equation}\label{eq:cross}
    q_j(x,y_z)\le a_i\le U/3\qquad\text{for some }j\in I.
\end{equation}
If $I$ is empty, such a pair $x,z$ cannot exist.

\paragraph{Shortening a chain in $A$.}
Suppose there is an $h$-chain in $A$ in the metric $\rho$ whose endpoints
are at distance greater than $2u_1$. We will shorten the chain $m$ times. Each step selects one point $x_i$ for which~\eqref{eq:cross} holds with every point $z$ of the retained subchain. This will give too many witness pairs for \Cref{lem:pairs}.

At step $i$, the current chain has endpoints $s,t$ with
$\rho(s,t)>2u_i$. Let $K$ be the $w_i$-component of $A_i$ in $q$
containing $s$, and let $x_i$ be the last point of the chain in $K$.
Since $\rho\le q$ on $X$, we have $\diam_\rho K\le u_i$. In particular,
$t\notin K$. Let $z_0$ be the point immediately after $x_i$. We have
\[
    \rho(z_0,t)\ge \rho(s,t)-\rho(s,x_i)-\rho(x_i,z_0)
           >u_i-h>2u_{i+1}.
\]
Keep the subchain starting at $z_0$ and ending at the first point at
distance greater than $2u_{i+1}$ from $z_0$. The drawing shows the order of the visits along the chain.
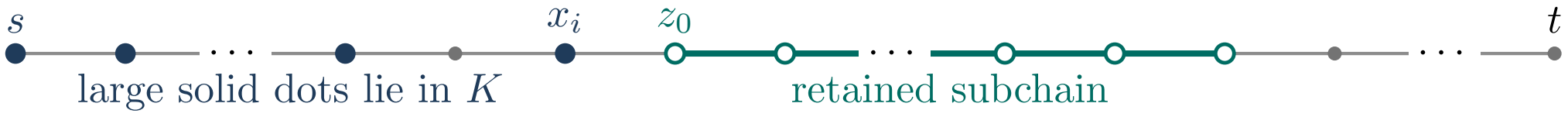
\begin{center}
\begin{tikzpicture}[x=0.94cm,y=0.72cm,font=\small]
  \draw[black!45,thick] (0,0)--(14,0);
  \draw[segment,line width=1.5pt] (6,0)--(11,0);
  \foreach \i in {4,12,14} \fill[black!55] (\i,0) circle(1.7pt);
  \foreach \i in {0,1,3,5} \fill[tree] (\i,0) circle(2.5pt);
  \foreach \i in {6,7,9,10,11}
    \draw[draw=segment,fill=white,line width=0.9pt] (\i,0) circle(2.25pt);
  \foreach \i in {2,8,13} \node[fill=white,inner sep=2pt] at (\i,0) {$\cdots$};
  \node[above,tree] at (0,0.06) {$s$};
  \node[above,tree] at (5,0.06) {$x_i$};
  \node[above,segment] at (6,0.06) {$z_0$};
  \node[above] at (14,0.06) {$t$};
  \node[below,tree] at (2.5,-0.05) {large solid dots lie in $K$};
  \node[below,segment] at (8.5,-0.05) {retained subchain};
\end{tikzpicture}
\end{center}
Every point $z$ of the retained subchain lies outside $K$, since
$x_i$ was the last visit to $K$. By the stopping rule and the bound $h$ on the last step, every such $z$ satisfies
\[
 \rho(x_i,z)\le \rho(x_i,z_0)+\rho(z_0,z)
          \le h+(2u_{i+1}+h)\le 4u_{i+1}.
\]
Thus \eqref{eq:cross} applies to $x_i$ and every retained $z$.
The retained subchain has endpoints at distance greater than
$2u_{i+1}$, as required for the next step.

After $m$ steps choose any point $x_{m+1}$ of the last retained subchain. For $i<j$, the point $x_j$ lies in the subchain retained at step $i$. By~\eqref{eq:cross}, some $s\in I$ satisfies $q_s(x_i,y_{x_j})\le U/3$. This contradicts \Cref{lem:pairs} applied to the $m_k+1$ pairs $(x_i,y_{x_i})$. Thus every $h$-component of $A$ in $\rho$ has diameter at most $2u_1\le H/50$.

\paragraph{Applying the argument twice.}
The subsequence from $H$ to $h$ has $4m+1=P$ gaps. Divide the
$P^2$ gaps from $U$ to $V$ into $P$ consecutive blocks of $P$ gaps
each. In each block, use \Cref{lem:tree} at each step size $w_i$ to obtain $A_i,B_i$, and apply
the argument with $\sigma=q$. This gives a partition of the same
set $F$ for each block. For a block with endpoints $H>h$, the
$h$-components of the two classes in $\rho$ and $q$, respectively, have
diameter at most $H/50$.

Keep only the block endpoints. The resulting list has $P$ gaps.
For each pair $u_i>w_i$ needed in the second application, take the
partition for the block with these endpoints and exchange its two
classes. The $w_i$-components of the first class in $q$ and those of
the second class in $\rho$ have diameter at most $u_i/50\le u_i$.
Since \eqref{eq:invariant} holds on the subsequence, we can apply the
argument with $\sigma=\rho$, $H=U$ and $h=V$. This gives the claimed
bound $U/50$ for both colors in $\rho$.
\end{proof}

\subsection{Sparse Partition Covers in Euclidean Space}\label{sec:obstruction}

We apply Lebesgue's covering theorem to pass from a neighborhood cover of the grid to a lower bound on its multiplicity. This also bounds the number of partitions from below, since each partition contributes only one set through each point.

\begin{lemma}[Lebesgue's covering theorem, {\cite[Theorems~1.7.8 and~1.8.15]{Engelking1978}}]\label{thm:lebesgue}
If no member of a finite relatively open cover of $[0,L]^d$, $L>0$, meets two opposite faces, some point belongs to at least $d+1$ members.
\end{lemma}

\begin{lemma}[The Euclidean partition bound]\label{lem:sc-euclidean}
For every integer $d\ge1$, every nonempty finite $X\subseteq\R^d$ and every $r>0$, there is a $(d+1)$-sparse partition cover of $X$ at radius $r$ with maximum part diameter $O_d(r)$.

Conversely, let $L\ge1$ be an integer and let $X_L=\{0,\ldots,L\}^d$ have Euclidean distance. Every $d$-sparse neighborhood cover of $X_L$ at radius $2\sqrt d$ has a member of diameter at least $L-2\sqrt d$. In particular, $d+1$ is the minimum number of partitions for a uniform diameter bound, and $\scov(\R^d)=d+1$.
\end{lemma}

\begin{proof}
The construction in \Cref{sec:pair} gives $d$ trees of stretch at most $8A_d$ on $X$. Apply \Cref{thm:cover} with $k=d$ and $\alpha=8A_d$.

For the converse, let $\mathcal U$ be a $d$-sparse neighborhood cover of $X_L$ at radius $2\sqrt d$ and let $M$ be its maximum diameter. To preserve multiplicity when passing to the cube, we enlarge only the centers of balls contained in a member. For each $U\in\mathcal U$, put
\[
 C_U=\{x\in X_L:B_{X_L}(x,2\sqrt d)\subseteq U\},\qquad
 O_U=\bigcup_{x\in C_U}\{z\in[0,L]^d:\norm{x-z}_2<\sqrt d\}.
\]
The sets $C_U$ cover $X_L$. Rounding each coordinate to a nearest integer puts every point of the cube within $\sqrt d/2$ of the grid. Thus the nonempty sets $O_U$ form a relatively open cover of the cube.

Fix $z$ in the cube and choose a nearest grid point $p$. For every $U$ with $z\in O_U$ there is an $x\in C_U$ with
\[
 \norm{p-x}_2\le \norm{p-z}_2+\norm{z-x}_2
 <\sqrt d/2+\sqrt d<2\sqrt d.
\]
Hence $p\in U$ for every such $U$. Sparsity at the single point $p$ bounds the multiplicity at $z$ by $d$. By \Cref{thm:lebesgue}, some $O_U$ meets two opposite faces. It follows that
\[
 L\le\diam O_U\le\diam C_U+2\sqrt d\le M+2\sqrt d.
\]
Letting $L$ grow at this fixed radius rules out a uniform diameter bound with multiplicity $d$, in particular with $d$ partitions.
\end{proof}

\begin{proof}[Proof of the lower bound in \Cref{thm:main}]
Suppose that $k$ trees suffice for all finite subsets of $\R^d$ with a common stretch bound, even allowing Steiner vertices. By \Cref{thm:cover}, $k+1$ partitions suffice with a uniform diameter bound. By \Cref{lem:sc-euclidean}, $k+1\ge d+1$. Thus $\tc(\R^d)\ge d$, which together with \Cref{sec:pair} proves \Cref{thm:main}.
\end{proof}

For $d-1$ trees, the diameter bound in~\eqref{eq:conversion-bound} gives the following lower bound on the stretch.

\begin{corollary}\label{cor:polynomial}
For every fixed $d\ge2$, put $\epsilon_d=1/(d\Lambda_{d-1})$.
On $X_L$ with $n=(L+1)^d$ points, every Steiner tree cover of size $d-1$ has stretch $\Omega_d(n^{\epsilon_d})$. For each integer $n\ge 2^d$ the same lower bound holds for some $n$-point subset of $\R^d$.
\end{corollary}

\begin{proof}
A cover of stretch $\alpha$ on $X_L$ gives, by \Cref{thm:cover} at radius $2\sqrt d$ and \Cref{lem:sc-euclidean},
\[
 \tfrac12 n^{1/d}\le L
 \le 2\sqrt d\bigl(2(100\alpha)^{\Lambda_{d-1}}+3\bigr)
 \le 10\sqrt d\,(100\alpha)^{\Lambda_{d-1}}.
\]
Raising both sides to the power $1/\Lambda_{d-1}$ gives the grid bound.

For arbitrary $n\ge 2^d$, take $L=\lfloor n^{1/d}\rfloor-1$. The grid has at least $n/2^d$ and at most $n$ points. Add distinct points outside the grid until there are $n$ points. Every Steiner tree cover of this set restricts to the grid with the same stretch bound, since the additional points may serve as Steiner vertices.
\end{proof}

\subsection{Hierarchies, Sparse Covers, and Dimension}\label{sec:parameters}

The partitions in \Cref{thm:cover} can be chosen independently at each radius. We can make them nested across scales without increasing their number if we allow a larger diameter constant.

\begin{definition}[Hierarchical partition family]\label{def:hpf}
Fix $\mu>1$ and $\gamma\ge1$. A \emph{hierarchical partition family} (HPF) of size $k$ on a finite metric space $X$ consists of partitions $P_i^j$ of $X$, for $i\in[k]$ and $j\in\Z$, satisfying the following conditions.
\begin{enumerate}[topsep=2pt,itemsep=1pt,label=(\roman*)]
\item For each $i$, every part of $P_i^j$ is contained in a part of $P_i^{j+1}$.
\item Every part of $P_i^j$ has diameter at most $\mu^j$.
\item For each $x\in X$ and $j\in\Z$, some $i\in[k]$ satisfies
$B_X(x,\mu^j/\gamma)\subseteq P_i^j(x)$, where $P_i^j(x)$ is the part containing $x$.
\end{enumerate}
We require each hierarchy to consist of singletons at sufficiently small scales and to have just one part at sufficiently large scales.
\end{definition}

We use the padded hierarchical partition families of Bartal, Fandina, and Neiman~\cite{bartal2022covering}, with increasing scales as in Le et al.~\cite{LPTT2026}. Only finitely many levels are nontrivial. A finite hierarchy extends to all integer levels by repeating its singleton and one-part partitions at the two ends.

\begin{definition}[Uniform parameters]\label{def:parameters}
In (i)--(iii), each parameter is the least positive integer $k$ satisfying the stated condition, with constants uniform over all nonempty finite subspaces $X'$ of $X$. Each of the four parameters is $\infty$ if its defining condition cannot be met.
\begin{enumerate}[topsep=2pt,itemsep=1pt,label=(\roman*)]
\item $\tc(X)$ requires an $(\alpha,k)$-tree cover of every $X'$ for some fixed $\alpha$.
\item $\hpf(X)$ requires an HPF of size $k$ on every $X'$ for some fixed $\mu,\gamma$.
\item $\scov(X)$ requires, for every $X'$ and $r>0$, a $k$-sparse neighborhood cover at radius $r$ with maximum diameter at most $Cr$, for some fixed $C$.
\item The \emph{Assouad--Nagata dimension} $\AN(X)$~\cite{Assouad1982,LS2005} is the least integer $n\ge0$ for which there exists a constant $C>0$ such that, for every $r>0$, $X$ admits a cover by sets of diameter at most $Cr$ in which each ball $B_X(x,r)$ \emph{meets} at most $n+1$ sets.
\end{enumerate}
\end{definition}

In (iii) one set must contain the whole ball, and we count sets through a point. In (iv) we count sets meeting a ball. By \Cref{lem:compactness}, it suffices to test (iv) on finite subspaces with a common $C$.

We now prove the relations in \Cref{thm:parameters},
\[
 \tc(X)\le\hpf(X)=\scov(X)=\AN(X)+1\le\tc(X)+1.
\]
\Cref{thm:cover} gives $\scov(X)\le\tc(X)+1$. To relate the other parameters, we pass from covers to colorings, from colorings to hierarchies, and from hierarchies to trees.

\paragraph{Equivalent cover conditions.}
Both notions of multiplicity admit the same characterization by monochromatic components.

\begin{lemma}[Cover multiplicities, Licht~{\cite{Licht2024}}]\label{lem:sc-an}
For a nonempty metric space $X$ and an integer $k\ge1$, the following are equivalent.
\begin{enumerate}[topsep=2pt,itemsep=1pt,label=\textup{(\roman*)}]
\item $\scov(X)\le k$.
\item There is a constant $C$ such that, for every nonempty finite $X'\subseteq X$ and $r>0$, $X'$ has a cover by sets of diameter at most $Cr$ in which each ball $B_{X'}(x,r)$ meets at most $k$ sets.
\item There is a constant $c$ such that, for every nonempty finite $X'\subseteq X$ and $s>0$, we can color $X'$ with $k$ colors so that every monochromatic $s$-component has diameter at most $cs$.
\end{enumerate}
In each implication the new diameter constant depends only on $k$ and the given constant.
\end{lemma}

We use Licht's equivalences on each finite $X'$, where all subsets are open. Changing from open to closed balls or from test sets of diameter $s$ to balls of radius $s$ costs at most a factor of two in the scale~\cite{LS2005}. In \textup{(iii)} the monochromatic components form $k$ families, with distinct sets in each family more than $s$ apart. Conversely, given such a cover, color each point by any family covering it~\cite{LS2005}.

To pass to the whole space, view $X$ as a complete graph with edge lengths given by its metric. Each finite induced subgraph then carries precisely the subspace metric. We use Distel's criterion with $(k-1)$-dimensional control function $f(s)=cs$ and $\epsilon=1$. The last assertion uses the characterization by separated families due to Lang and Schlichenmaier~\cite{LS2005}.

\begin{lemma}[Finite tests, Distel~{\cite{Distel2026}}]\label{lem:compactness}
Let $X$ be a nonempty metric space and $k\ge1$ an integer. If condition \textup{(iii)} of \Cref{lem:sc-an} holds with constant $c$, then it holds on $X$ itself with constant $2c$. Conversely, any such coloring of $X$ restricts to its finite subspaces. In particular, the conditions in \Cref{lem:sc-an} are equivalent to $\AN(X)\le k-1$.
\end{lemma}

\paragraph{Hierarchies and trees.}
We use one reduction to construct nested partitions from colorings at all scales and another to turn each hierarchy into a tree.

\begin{lemma}[Le, Pham, Than, and Tran~{\cite{LPTT2026}}]\label{lem:hpf}
Let $X$ be a finite metric space with minimum distance $2$. Suppose that for every $s>0$ there is a $k$-coloring of $X$ in which every monochromatic $s$-component has diameter at most $cs$. Then $X$ admits an HPF of size $k$ with
\[
 \mu=6(3c+2),\qquad \gamma=2(3c+2).
\]
\end{lemma}

The normalization does not affect the number of hierarchies. When all distances are multiplied by $a>0$, move level $j$ to $j+\lceil\log_\mu a\rceil$. Since $a\le\mu^{\lceil\log_\mu a\rceil}<\mu a$, the diameter and padding requirements hold with $\gamma$ replaced by $\mu\gamma$. A singleton needs only the trivial partition.

\begin{lemma}[Bartal, Fandina, and Neiman~{\cite{bartal2022covering}}]\label{lem:hpftc}
An HPF of size $k$ with parameters $\mu,\gamma$ on a finite metric space $X$ gives a $(\mu\gamma,k)$-Steiner tree cover of $X$.
\end{lemma}

The padding fraction in the notation of Bartal et al.\ is $1/\gamma$. Their reduction uses the ratio $\mu$ between consecutive scales, so we may keep just the levels from a common singleton partition to a common one-part partition.

\begin{proof}[Proof of \Cref{thm:parameters}]
By \Cref{lem:sc-an,lem:compactness}, $\scov(X)=\AN(X)+1$. Applying \Cref{lem:hpf} to the colorings in \Cref{lem:sc-an}\textup{(iii)} gives $\hpf(X)\le\AN(X)+1$, with uniform parameters after rescaling. Conversely, given $k$ hierarchies and a radius $r$, use the least level $j$ with $\mu^j/\gamma\ge r$ in each hierarchy. Each $r$-ball lies in a part of some partition at this level, and all parts have diameter at most $\mu^j<\mu\gamma r$. These $k$ partitions give a $k$-sparse partition cover, so $\scov(X)\le\hpf(X)$.

By \Cref{lem:hpftc}, $k$ hierarchies give $k$ Steiner trees of stretch $\mu\gamma$. Contract any zero-length edges and apply \Cref{lem:steiner} to each tree. This gives $k$ trees on the terminals with stretch at most $8\mu\gamma$. Thus $\tc(X)\le\hpf(X)$. Finally, \Cref{thm:cover} gives $\scov(X)\le\tc(X)+1$. These implications also cover infinite parameter values.
\end{proof}

All bounds are uniform over families of finite metric spaces whenever the input constants are uniform. In particular, the stretch in the upper bound depends only on the number of colors and the diameter constant in \Cref{lem:sc-an}\textup{(iii)}.

\section{The Upper Bound}\label{sec:grid}

We first construct spanning trees of a grid. Requiring each tree edge to be a unit grid edge will allow us to measure paths inside a block by counting steps along its coordinate axes.

\begin{definition}[Standard grid]\label{def:grid}
Let $d\ge 1$ and $h\ge 0$ be integers, and let $D=3^h+1$. The standard grid $G_{d,D}$ has vertex set $V=\{0,\ldots,D-1\}^d$. Two vertices are adjacent if they differ by one in just one coordinate and agree in all others. Each edge has length one. Thus there are $D$ vertices and $D-1=3^h$ edges on each coordinate line, and $D^d$ vertices in total.
\end{definition}

\begin{lemma}[Grid bound]\label{lem:unit}
For every $d\ge 1$ and $D=3^h+1$, there are $d$ spanning trees $T_0,\ldots,T_{d-1}$ of $G_{d,D}$ such that for all $p,q\in V$,
\[
 \norm{p-q}_2\le \min_{0\le i<d}\dist_{T_i}(p,q)
 \le A_d\norm{p-q}_\infty+B_d,
\]
where $A_d$ and $B_d$ depend only on $d$.
\end{lemma}

Since distinct grid vertices are at distance at least one, \Cref{lem:unit} gives an $(A_d+B_d,d)$-tree cover. We keep track of the additive term because it disappears in the grid reduction in \Cref{lem:transfer}. In particular, we will obtain an $(8A_d,d)$-tree cover for any finite nonempty subset of $\R^d$.

\subsection{Blocks, Doors and Tree Constructions}\label{sec:construction}
For $m\in\{3^r:0\le r\le h\}$, let
\[
 L_m=\{0,m,2m,\ldots,D-1\}.
\]
At each stage, the \emph{active vertices} form a product $L_{m_1}\times\cdots\times L_{m_d}$, where $m_j$ is the spacing on axis $j$. Two active vertices are neighbors if they are consecutive on one coordinate line of this product. The interval between them has length $m_j$ if the line is parallel to axis $j$.

\begin{definition}[Steps, rounds and birth times]\label{def:step}
Initially $m_1=\cdots=m_d=D-1=3^h$. A \emph{step on axis $j$} replaces $L_{m_j}$ by $L_{m_j/3}$ and leaves the other coordinate sets unchanged. Thus the step trisects every active interval parallel to axis $j$. A \emph{round} consists of $d$ steps, one on each axis in the order $1,\ldots,d$.

The \emph{birth time} $\tau_j(a)$ of a coordinate value $a$ on axis $j$ is the number of the step in which $a$ first appears on that axis. The initial values $0$ and $D-1$ have birth time zero.
\end{definition}

After $r$ complete rounds, every axis has spacing $3^{h-r}$. We stop after $h$ rounds, when the active grid is precisely the unit grid. If $h=0$, all vertices are active from the start.
Initially the only block is $[0,D-1]^d$. At a step on axis $j$, we split each current block into thirds along $j$. Each child includes its boundary, so paths in adjacent children can meet on their common face.

\begin{definition}[Blocks and doors]\label{def:block}
At a stage with spacings $m_1,\ldots,m_d$, a \emph{block} is a box
\[
 B=\prod_{j=1}^d [a_j,a_j+m_j],
 \qquad a_j,a_j+m_j\in L_{m_j}.
\]
Two distinct blocks at this stage are \emph{adjacent} if they share a corner, even if they meet only at that corner.

Fix adjacent blocks $B,B'$. At this or any finer stage, let $x\in B$ and $y\in B'$ be active vertices of the same color $i$ (\Cref{def:color}). A common corner $z$ of $B,B'$ is a \emph{door of color $i$} for $x,y$ if $z$ has color $i$ and both vertices reach $z$ along paths of color $i$ at this stage, inside $B$ and $B'$, respectively.
\end{definition}

The corners of the current blocks are precisely the active vertices. A block at a finer stage is contained in a unique block at any given coarser stage. We call the latter its \emph{ancestor} at that stage. Uniqueness holds because each block has positive length in every coordinate, even though a vertex can belong to several blocks.

We want the two vertices inserted in the same interval to have the same color. This suggests ignoring the coordinate that has just been inserted. At the same time, new vertices that are neighbors in a transverse direction should have different colors. Since every spacing is odd, moving one grid interval in a transverse direction changes the parity of exactly one of the remaining coordinates.

\begin{definition}[Omitted axis and color]\label{def:color}
For an active vertex $v$, its \emph{omitted axis} $\nu(v)$ is the axis $j$ with the largest birth time $\tau_j(v_j)$. At an initial corner, set $\nu(v)=d$. The \emph{color} of $v$ is the number of odd coordinates outside the omitted axis,
\begin{equation}\label{eq:color}
 c(v)=\bigl|\{j\in\{1,\ldots,d\}:j\ne\nu(v)\text{ and }v_j\text{ is odd}\}\bigr|.
\end{equation}
\end{definition}

Only one axis is refined in each step, so positive birth times on distinct axes cannot tie. The colors range from $0$ to $d-1$. Once $v$ becomes active, its coordinates and their birth times are fixed, so its omitted axis and color never change.



\paragraph{The color forests.}
For each $i\in\{0,\ldots,d-1\}$, let $F_i$ be the graph on the active vertices of color $i$. Two such vertices are joined if they are neighbors in the active grid. We draw the edge as the interval between them and give it the length of that interval. A path of color $i$ is a path in $F_i$.

\begin{lemma}[Refining a forest]\label{lem:forest}
Fix a step on axis $j$ and two vertices $v,w$ that are neighbors along $j$ just before the step. The step inserts two adjacent active vertices $v',w'$ between them, in the order $v,v',w',w$. The new vertices have the same color as each other and as at least one of $v,w$. Their common color is
\[
 c(v')=c(w')=i=\bigl|\{\ell\ne j : v_\ell\text{ is odd}\}\bigr|.
\]
On this interval the step changes $F_i$ in one of two ways.
\begin{enumerate}[label=(\roman*)]
 \item If both endpoints have color $i$, replace the edge $vw$ by the path $v,v',w',w$.
 \item If only one endpoint has color $i$, attach the path $v,v',w'$ at $v$ or the path $w,w',v'$ at $w$, according to which endpoint has color $i$.
\end{enumerate}
These operations describe all changes in the step. For every color $i$ and at every stage, $F_i$ is a forest with exactly $\binom{d-1}{i}$ components.
\end{lemma}

\begin{proof}
The $j$-coordinates of $v'$ and $w'$ have just appeared. Both vertices therefore omit $j$ and agree with $v$ in all coordinates they count. This gives the formula for $i$.

If an old endpoint omits $j$, the same formula gives its color. Suppose neither endpoint omits $j$. They then omit the same axis $k\ne j$, since their coordinates and hence their birth times agree away from $j$. The two $j$-coordinates have opposite parities because their difference is the odd spacing $m_j$. At exactly one endpoint the $j$-coordinate has the same parity as the common $k$-coordinate. At that endpoint, omitting $k$ counts as many odd coordinates as omitting $j$, giving color $i$.

This proves (i) and (ii) along the interval. In any other direction, a neighbor of a new vertex is also new and omits $j$. The two vertices differ in the parity of just one counted coordinate, so their colors differ by one. Thus no new edge joins different intervals. All old edges transverse to $j$ remain in place.

Initially every vertex omits $d$. To specify an edge of color $i$ parallel to axis $d$, choose which $i$ of coordinates $1,\ldots,d-1$ equal the odd endpoint $D-1$. The two choices for coordinate $d$ give its endpoints. Changing any of the other coordinates changes the color, so these $\binom{d-1}{i}$ edges form a matching. Subdividing an edge and attaching a path at just one vertex both preserve acyclicity and the number of components.
\end{proof}

Fix a block with edge $vw$ and order its children from $v$ to $w$. If $v$ has color $i$, the path $v,v',w'$ uses $v'$ as a door between the first two children. If $w$ has color $i$, the path $v',w',w$ uses $w'$ as a door between the last two children.

In general, all vertices later inserted in the open interval $vw$ have the same color because each omits $j$ and agrees with $v$ off $j$. The endpoints may have different colors.

In particular, every current forest edge survives in each finer forest as a straight path of the same length. We will use this fact when we concatenate paths constructed at different stages.

\paragraph{Completing the forests.}\label{sec:completion}
Let $F_i^*$ be $F_i$ after all $h$ rounds. Its edges have unit length. We want every grid vertex to have a short path to $F_i^*$ in the tree we construct. We first find such paths in the grid and then choose the edges of the tree so that the paths can be used simultaneously.

\begin{lemma}[Completion]\label{lem:complete}
For each color $i$, there is a spanning tree $T_i$ of $G_{d,D}$ containing $F_i^*$ in which every vertex reaches $F_i^*$ along at most $d$ added edges.
\end{lemma}

\begin{proof}
Fix a color $i$ and a grid vertex $p=(p_1,\ldots,p_d)$. We look for a vertex $q=(q_1,\ldots,q_d)$ of color $i$ within $d$ grid edges of $p$. By \Cref{def:color}, it suffices to make exactly $i$ of $q_1,\ldots,q_{d-1}$ odd and to ensure that $q$ omits axis $d$.

For $1\le j\le d-1$, choose $q_j$ odd if $j\le i$ and even otherwise. Keep $p_j$ if it has the prescribed parity. If it does not, use either neighboring integer in $[0,D-1]$. At least one is available even at the boundary, and either choice reverses parity.

To make $q$ omit axis $d$ when $h\ge1$, we choose $q_d$ among the values inserted in the very last step. This step changes the spacing on axis $d$ from three to one, so it inserts exactly the integers not divisible by three. Keep $q_d=p_d$ if $3\nmid p_d$. Otherwise take a neighboring integer in $[0,D-1]$. All other axes already have unit spacing before this step, so $\tau_d(q_d)>\tau_j(q_j)$ for every $j<d$. Hence $\nu(q)=d$.

For $h=0$ take $q_d=p_d$, since every vertex is an initial corner and already omits $d$. In both cases the odd coordinates outside axis $d$ are precisely those with $1\le j\le i$. Hence $c(q)=i$ and
\[
 \dist_{G_{d,D}}(p,q)=\sum_{j=1}^d |p_j-q_j|\le d.
\]


Let $\delta_i(p)$ be the grid distance from $p$ to $V(F_i^*)$. Starting with $F_i^*$, process the vertices with $\delta_i(p)>0$ in increasing order of this distance. Attach $p$ by one unit edge to a neighbor with distance $\delta_i(p)-1$, which exists on a shortest path. Each such attachment adds a leaf and preserves the component count. Following the chosen edges decreases the distance by one at each step, so $p$ reaches $F_i^*$ in $\delta_i(p)\le d$ steps.

Whenever more than one component remains, add any unit grid edge whose endpoints lie in different current components. The grid is connected, so such an edge exists. Each addition merges two components without creating a cycle. By \Cref{lem:forest}, after $\binom{d-1}{i}-1$ such merges we have a spanning tree, and all previously constructed paths remain in it.
\end{proof}

In dimension two, both $F_0^*$ and $F_1^*$ are trees on their own color classes. Only the leaf additions are needed. In dimension three, $F_1^*$ has two components, one from each initial edge with $(p_1,p_2)=(0,D-1)$ or $(D-1,0)$. One further edge is necessary.

For a deterministic choice, use the lexicographically first eligible neighbor at each attachment. At each merge, order the endpoints of every eligible edge lexicographically and choose the first resulting pair. The stretch bound holds for every choice, as all the paths we use after reaching $F_i^*$ stay within a single component of $F_i^*$.

\subsection{Connections Inside a Block}\label{sec:interior}

To connect two points through a door of color $i$, we first connect each point to \emph{some} corner of color $i$ in its own block. We then need to connect both corners to the \emph{same} door. The following lemma gives the first connection. A path inside a block may use its boundary.

\begin{lemma}[Connections inside a block]\label{lem:interior}
Let $C$ be a block of side lengths $m_1,\ldots,m_d$. At this or any finer stage with spacings $t_1,\ldots,t_d$, every active vertex of color $i$ in $C$ can reach a color-$i$ corner of $C$ inside $C$ in the forest at that stage. The path has length at most
\begin{equation}\label{eq:cost}
 \sum_{j=1}^d(m_j-t_j).
\end{equation}
\end{lemma}

\begin{proof}
We induct on the number of refinement steps. With no refinement the only active vertices in $C$ are its corners. Suppose the first step trisects $C$ on axis $j$. In any child containing the given vertex, induction gives a path to a corner of that child. Its length is bounded by~\eqref{eq:cost} minus $2m_j/3$, since the child's side on axis $j$ has length $m_j/3$.

If the child corner is new, it lies on an edge of $C$. By \Cref{lem:forest}, it reaches an endpoint of its color along this edge at cost at most $2m_j/3$. The segment survives as a path of the same length in the finer forest. If the path leaves the child, the new corner serves as a door to the next child. The whole path stays in $C$. An old child corner is already a corner of $C$, so in either case the total cost satisfies~\eqref{eq:cost}.
\end{proof}

Suppose that at the end of a round two blocks $C,C'$ of side $s$ have the following property. Every corner of color $i$ in either block can reach the same vertex $z$ in the current forest at cost at most $K$. For any subsequent refinement down to unit spacing, two vertices $y\in C$ and $y'\in C'$ of color $i$ can then be joined by the walk
\begin{equation}\label{eq:through-corners}
 y\xrightarrow{\ \le d(s-1)\ }v
 \xrightarrow{\ \le K\ }z
 \xrightarrow{\ \le K\ }v'
 \xrightarrow{\ \le d(s-1)\ }y'
\end{equation}
in $F_i^*$. Indeed, \Cref{lem:interior} supplies corners $v,v'$ and the two paths incident to $z$ are already present. If $C,C'$ have distinct ancestors $B,B'$ with common corner $z$ and the paths to $z$ stay in the respective ancestors, then $z$ is a door of color $i$ between $B$ and $B'$ for this connection. Requiring the bound for \emph{every} corner lets us choose $i,z$ using only the current forest.

\subsection{Choosing a Common Door}\label{sec:corner}

At the end of a round, call a block \emph{incident} to a vertex $u$ if it has $u$ as a corner. The initial stage counts as the end of round zero. Put $N=2(2d)^d$.

\begin{lemma}[Connecting incident blocks through their ancestors]\label{lem:uniform}
Fix the end of any round, let $s$ be the current spacing, and let $u$ be any active vertex. Put
\[
 M=\min\{3^Ns,3^h\}.
\]
There is a stage $L$ between spacings $M$ and $s$, inclusive, and a vertex $z$ active at $L$ with the following property. For each current block $C$ incident to $u$, its ancestor $B$ at $L$ has $z$ as a corner. Every corner of $C$ of color $i=c(z)$ reaches $z$ inside $B$ in the current $F_i$ at cost at most
\begin{equation}\label{eq:corner-bound}
 M+d(M-s).
\end{equation}
For any two distinct such ancestors, $z$ is a common door of color $i$ for these connections.
\end{lemma}

\begin{proof}[Proof of \Cref{lem:uniform} for a single ancestor]
If all the blocks incident to $u$ lie in one block $B$ of side $M$, take $L$ at spacing $M$ and let $z$ be its all-even corner. Each side has odd length, so exactly one endpoint on each axis is even. A corner of color $0$ has at most one odd coordinate. It therefore equals the all-even corner or is joined to it by an edge of length $M$. By \Cref{lem:interior}, each color-$0$ corner of a current block in $B$ reaches a corner of $B$ of color $0$ at cost at most $d(M-s)$. Adding the edge to $z$ if necessary gives~\eqref{eq:corner-bound}. This includes the case of at most $N$ completed rounds, since then $M=3^h$.
\end{proof}

For the rest of the proof assume there are at least two such ancestors. We choose a common corner $z$ and show that it serves as a door for all the required connections. We use only the last $N$ completed rounds. Number their endpoints locally by levels $0,\ldots,N$ with spacings
\[
 \lambda_r=M/3^r\qquad(0\le r\le N).
\]
Level $0$ is the start of these rounds and level $N$ is the current stage.

\begin{definition}[Fixed and free axes]\label{def:axes}
On a consecutive range of levels, axis $j$ is \emph{fixed} if some value $w_j$ is an endpoint of every grid interval containing $u_j$ on axis $j$ at every level in the range. Otherwise $j$ is \emph{free} on the range.
\end{definition}

The intervals are closed, so if $u_j$ lies on an internal cut we consider the intervals on both sides. Since there are at least two ancestors of the incident blocks at level $0$, at least one coordinate of $u$ is on a level-$0$ cut. This axis stays fixed with $w_j=u_j$. Other axes can become fixed when we restrict the range.

\begin{lemma}[Selecting the levels]\label{lem:range}
Among levels $0,\ldots,N-1$ there are $2d$ consecutive intervals of $b\ge2$ levels each, with the same set $F$ of free axes on each interval and on their union. At least one axis is fixed on the union.
\end{lemma}

\begin{proof}
Starting with the entire range, divide the range into $2d$ equal consecutive intervals. A fixed axis stays fixed on each interval. If a free axis becomes fixed on some interval, restrict to that interval and repeat. Each restriction decreases the number of free axes, initially at most $d-1$. Thus at most $d$ divisions suffice. Since $N=2(2d)^d$, all divisions are exact and the final intervals have length at least two.
\end{proof}

\begin{figure}[htbp]
\centering
\begin{tikzpicture}[x=2.48cm,y=1cm,font=\small]
\foreach \k/\idx in {0/1,2/2,4/3}{
 \fill[tblue!9] (\k,0) rectangle +(1,.52);
 \draw[black!70,thin] (\k,0) rectangle +(2,.52);
 \draw[black!55,thin] (\k+1,0)--(\k+1,.52);
 \node[tblue] at (\k+.5,.26) {$I_{\idx}$};
 \node at (\k+1.5,.26) {$b$ levels};
 \draw[tblue,line width=1.6pt] (\k,-.10)--(\k+1,-.10);
 \draw[pathorange,line width=1.6pt] (\k+1,-.10)--(\k+2,-.10);
 \node[above] at (\k,.52) {$a_{\idx}$};
 \node[below] at (\k+1,-.13) {$a_{\idx}+b$};}
\end{tikzpicture}
\caption{The selected levels for $d=3$ and $b=12$. During the blue part of each pair, both endpoints on every free axis are replaced. The first blue part ends at $L=a_1+b$. The orange part after $I_1$ gives us at least one full round of cuts before $I_2$.}\label{fig:windows}
\end{figure}
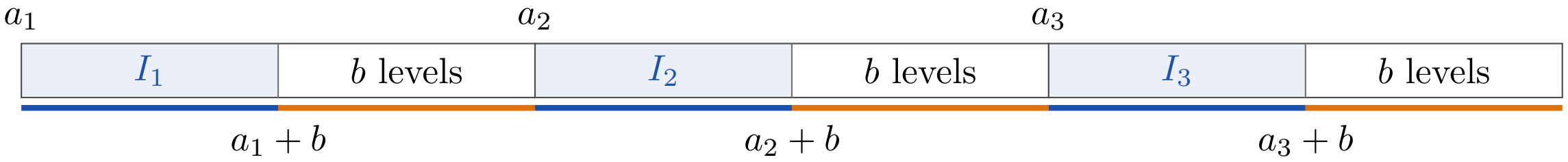

Let $P$ be the first selected level, and $R=P+2db-1$ the last. Fix an endpoint $w_j$ for each $j\notin F$ throughout $[P,R]$. Group the intervals in pairs as in \Cref{fig:windows}. For $k\in[d]$, write
\[
 a_k=P+2(k-1)b,\qquad
 I_k=\{\text{rounds from level }a_k\text{ to level }a_k+b\}.
\]
Thus $I_k$ comprises the $b$ rounds ending at levels $a_k+1,\ldots,a_k+b$. All these rounds end by level $R$. We use $I_1$ to choose the common corner. The remaining $d-1$ intervals will suffice to connect all the corners of its color.

\begin{lemma}[Loss of old endpoints]\label{lem:coordinates}
For each $k\in[d]$ and $j\in F$, neither endpoint of any axis-$j$ interval containing $u_j$ at level $a_k+b$ was present at level $a_k$.
\end{lemma}

\begin{proof}
Suppose an endpoint $w$ was present. Then $|w-u_j|\le\lambda_{a_k+b}$. At every level $r=a_k,\ldots,a_k+b-1$, the value $w$ is present and $|w-u_j|<\lambda_r$. Hence every interval containing $u_j$ at that level has $w$ as an endpoint. This makes $j$ fixed on the first interval of pair $k$, contradicting \Cref{lem:range}.
\end{proof}

\begin{lemma}[Choice of the common door]\label{lem:corner}
Let $L=P+b$ and $\ell=\lambda_L$. At level $L$, the ancestors of all current blocks incident to $u$ have a common corner $z$ with $z_j=w_j$ on every fixed axis and $z_j$ even on every free axis. Put
\[
 f=|F|,\qquad a=\bigl|\{j\notin F:w_j\text{ is odd}\}\bigr|.
\]
If $f>0$, then $\nu(z)\in F$ and $c(z)=a$. If $f=0$, then $c(z)\in\{a-1,a\}$.
\end{lemma}

\begin{proof}
Each ancestor contains $u$, so we can take $w_j$ on every fixed axis. If $f=0$, omitting a coordinate removes at most one of the $a$ odd entries.

Suppose $f>0$. Since some axis is fixed, $d\ge2$. On each free axis $j$ the value $u_j$ cannot be a grid coordinate at $L$. Otherwise the axis would be fixed on the interval starting at $a_2>L$. Thus on this axis all ancestors use the same interval at $L$. Take its even endpoint. By \Cref{lem:coordinates} for $k=1$, every such endpoint was inserted after level $P$, whereas all $w_j$ were already present at $P$. Consequently $z$ omits a free axis and counts exactly the $a$ odd fixed coordinates.
\end{proof}

\subsection{Connecting Corners to the Chosen Door}\label{sec:order}

Fix an incident block $C$ and let $B$ be its ancestor at level $L$. Write $i=c(z)$. To show that $z$ serves as a door, we connect every color-$i$ corner of $C$ to $z$ inside $B$. In the argument below a stage may occur between two complete rounds.

\begin{definition}[Covered corners]\label{def:covered}
At a stage from $L$ to the current level $N$, consider the corners of the ancestor of $C$ at that stage. For spacings $m_1,\ldots,m_d$, a corner $v$ of color $i$ is \emph{covered} if, in the forest at this stage, it reaches $z$ inside $B$ by a path of length at most
\begin{equation}\label{eq:budget}
 K=\ell+\sum_{j=1}^d(\ell-m_j).
\end{equation}
\end{definition}

We use \emph{uncovered} only for corners of color $i$. At $L$, the vertex $z$ and each of its neighbors of color $i$ in $B$ are covered. When we trisect on axis $j$, the budget increases by $2m_j/3$ for the old spacing $m_j$. A retained covered corner stays covered. By \Cref{lem:forest}, each new corner is joined along its parent edge to at least one old endpoint of its color and reaches every such endpoint at cost at most $2m_j/3$. Thus a new uncovered corner has an uncovered old endpoint of its color. In fact, every old endpoint of its color is uncovered.

\paragraph{How can a corner remain uncovered?}
Until level $R$, the ancestor interval on each fixed axis $e$ has $w_e$ as one endpoint. This holds between levels as well, since the interval on an axis changes only once per round. Its other endpoint has the opposite parity. Write $p_j(v)=v_j\bmod 2$ for the parity of coordinate $j$.

\begin{definition}[Errors and opposite parities]\label{def:error}
From level $L$ through level $R$, the set of \emph{errors} of a corner $v$ is
\[
 E(v)=\{e\notin F:v_e\ne w_e\}.
\]
We will consider ordered pairs of axes $(e,j)$ satisfying
\begin{equation}\label{eq:opposite}
 e\in E(v),\qquad j\in E(v)\cup F,\qquad p_e(v)\ne p_j(v).
\end{equation}
\end{definition}

A change on one fixed axis can replace an odd entry by an even one, and a change on another can do the reverse. Both changes together preserve the number of odd entries. The next lemma shows that such opposite parities are necessary for a corner to remain uncovered, allowing the second parity to come from a free axis as well.

\begin{lemma}[Opposite parities]\label{lem:opposite}
From level $L$ through level $R$, every uncovered corner $v$ admits a pair as in~\eqref{eq:opposite}.
\end{lemma}

\begin{proof}
We first show that an uncovered corner has at least one error if $f>0$, and at least two if $f=0$. At level $L$, suppose $f>0$ and there is no error. The fixed coordinates contribute $a$ odd entries. Since the color is $a$, at most one free coordinate can be odd. The even free endpoints were used for $z$, so $v$ equals or neighbors $z$ and is covered. When $f=0$, at most one error also gives $z$ or a neighbor.

These lower bounds on $|E(v)|$ persist by induction on the steps. For a new uncovered corner $v'$, take an uncovered old endpoint $v$ of the same color. Every error of $v$ remains an error of $v'$. Indeed, only the coordinate on the cut axis $j$ changes. If $j$ is fixed, the new value differs from the old endpoint $w_j$. In particular, an erroneous coordinate keeps its parity even when its value changes. Retained corners keep all their errors.

Now let $v$ be uncovered. If all coordinates on $E(v)\cup F$ were even, each error would replace an odd $w_e$ by an even entry, giving $c(v)\le a-|E(v)|$. If all were odd, each error would replace an even $w_e$ by an odd entry, giving $c(v)\ge a+|E(v)|+f-1$. For $f>0$ both inequalities contradict $c(v)=a$. For $f=0$ they contradict $c(v)\in\{a-1,a\}$ since $|E(v)|\ge2$. Thus both parities occur. We can choose any $e\in E(v)$ and then a $j\in E(v)\cup F$ of the opposite parity.
\end{proof}

For $d=1$ no such pair exists, so all corners of color $i$ are already covered at $L$. Suppose $d\ge2$. For distinct axes $e,j$, let $\delta(e,j)$ be the number of steps from $e$ to $j$ in the cyclic order $1,\ldots,d,1,\ldots$. It is an integer between $1$ and $d-1$.

\paragraph{A decrease in the cyclic distance.}
By level $a_2=L+b$ we have completed a full round since $L$. From then through level $R$, every erroneous coordinate $v_e$ was inserted at the most recent step on axis $e$. Indeed, the ancestor interval at that step retains $w_e$, and its other endpoint is newly inserted. This gives a lower bound on the birth time of the coordinate omitted by $v$.

\begin{lemma}[One trisection]\label{lem:cyclic}
Consider a step after level $a_2$ and up to level $R$. Let $v'$ be a new uncovered corner, $v$ a same-color old endpoint of its parent edge, and $(e,j)$ a pair satisfying~\eqref{eq:opposite} for $v$.
\begin{enumerate}[label=(\roman*)]
\item If the step is on an axis other than $j$, then $(e,j)$ still satisfies~\eqref{eq:opposite} for $v'$ and $v'_j=v_j$.
\item If the step is on $j$, then $v'$ has a pair $(e,k)$ satisfying~\eqref{eq:opposite} with $\delta(e,k)<\delta(e,j)$.
\end{enumerate}
\end{lemma}

\begin{proof}
The error on $e$ persists with the same parity, even for a cut on $e$. This proves (i).
For (ii), put $k=\nu(v)$. The new vertex $v'$ omits $j$ and agrees with $v$ away from $j$. Comparing their colors gives
\[
 p_k(v)=p_j(v)\ne p_e(v).
\]
In particular $k\ne e$. Since $v_e$ was inserted at the most recent step on $e$, the coordinate $v_k$ was inserted strictly later. It was already present before the current step on $j$. The axes between that step on $e$ and the current step on $j$ occur exactly once in cyclic order, and none is $j$. Hence $k$ lies strictly between $e$ and $j$.

If $k$ is fixed, its newly inserted value differs from $w_k$, which was present at level $P$. Thus $k\in E(v')\cup F$. Since $v'_k=v_k$ and $v'_e=v_e$, the pair $(e,k)$ has the required parities and smaller cyclic distance.
\end{proof}

\begin{lemma}[One interval of rounds]\label{lem:interval}
Let $2\le k\le d$ and $r\ge1$ be an integer. If every uncovered corner at level $a_k$ admits a pair in~\eqref{eq:opposite} of cyclic distance at most $r$, then at level $a_k+b$ every uncovered corner admits such a pair of distance at most $r-1$.
\end{lemma}

\begin{proof}
During $I_k$, we maintain the following stronger assertion. Each uncovered corner has either a pair of distance less than $r$ or a pair $(e,j)$ of distance $r$ for which the second coordinate $v_j$ was present at level $a_k$. The assertion holds at the start. Retained uncovered corners keep their pairs. For a new uncovered corner, apply \Cref{lem:cyclic} to an uncovered old endpoint of the same color. Either the distance decreases, or the pair and its second coordinate are preserved. This proves the assertion by induction.

At level $a_k+b$, a free axis has lost both old endpoints by \Cref{lem:coordinates}. On a fixed axis with an error, the erroneous endpoint has been replaced at the most recent step on that axis in $I_k$. Thus the second alternative is impossible.
\end{proof}

\begin{proof}[Proof of \Cref{lem:uniform} for several ancestors]
Take $L,z$ from \Cref{lem:corner}. For each incident block $C$, consider its ancestors as above. When $d\ge2$, \Cref{lem:opposite} gives the initial bound $d-1$ on the cyclic distance of a pair at level $a_2$. By \Cref{lem:cyclic}, a bound on this distance cannot increase between consecutive intervals. Applying \Cref{lem:interval} to $I_2,\ldots,I_d$ reduces the bound to zero. Since every pair has positive distance, no uncovered corner remains at level $a_d+b$. For $d=1$, \Cref{lem:opposite} already gives the conclusion at $L$.

Once every corner of color $i$ is covered, each subsequent trisection preserves full coverage by~\eqref{eq:budget} and \Cref{lem:forest}. This holds even after the fixed endpoints cease to be available. At the current spacing $s$, the budget is $\ell+d(\ell-s)\le M+d(M-s)$. The same $L,z$ work for every $C$, so $z$ is a common door of color $i$ between the distinct ancestors.
\end{proof}

\subsection{Connections between Incident Blocks}\label{sec:pair}

\begin{proof}[Proof of \Cref{lem:unit}]
Fix distinct vertices $p,q$, let $r=\norm{p-q}_\infty$ and $x=(p+q)/2$. For any color $i$, \Cref{lem:complete} gives paths in $T_i$ of length at most $d$ from $p,q$ to vertices $y,y'$ of $F_i^*$. Both are within $\ell_\infty$-distance
\[
 t=r/2+d
\]
of $x$. We select a scale that works for all these possible endpoints.

\paragraph{Case 1. The grid side is at least $3t$.}
Let $s$ be the smallest power of three at least $3t$. Then $3t\le s<9t$ and $s\le D-1$. At the end of the round with spacing $s$, round $x$ coordinatewise to a nearest active vertex $u$. Every $y$ in the above neighborhood satisfies
\[
 \norm{y-u}_\infty\le t+s/2\le 5s/6<s.
\]
Thus every block at spacing $s$ containing $y$ has $u$ as a corner. This also holds when $y$ lies on a cut.

Apply \Cref{lem:uniform} to $u$. Take $i=c(z)$ and the endpoints $y,y'$ supplied by \Cref{lem:complete} for this color. Choose incident blocks containing $y,y'$ and use~\eqref{eq:through-corners} with $K=M+d(M-s)$. For distinct ancestors at $L$ the walk goes through their common door $z$. For a single ancestor it stays in that block. Each endpoint reaches $z$ at cost at most
\[
 d(s-1)+M+d(M-s)\le (d+1)M.
\]
All these paths are in the same tree $T_i$. Adding the two initial paths and using $M\le3^Ns$ gives
\begin{equation}\label{eq:pair}
 \dist_{T_i}(p,q)\le 2d+2(d+1)M
 \le 2d+18(d+1)3^N(r/2+d).
\end{equation}

\paragraph{Case 2. The grid side is less than $3t$.}
Use $T_0$ and the initial block. Each endpoint reaches $F_0^*$ in at most $d$ edges. By \Cref{lem:interior} and the all-even corner argument, it then reaches the origin at cost at most $(d+1)(D-1)$. Thus the distance is at most $2d+2(d+1)(D-1)$, which also satisfies~\eqref{eq:pair}.

In both cases the upper bound is $A_dr+B_d$ for
\[
 A_d=9(d+1)3^N,\qquad B_d=2d+2dA_d.
\]
Each tree path consists of unit grid edges, so it dominates Euclidean distance by the triangle inequality. For $p=q$ both distances vanish.
\end{proof}

\paragraph{From the grid to finite point sets.}
We adapt the planar grid reduction of Bikeev, Kupavskii, and Turevskii to $k$ trees in $\R^d$. As the grid spacing tends to zero, both the rounding error and the additive term in \Cref{lem:unit} vanish.

\begin{lemma}[Grid reduction, cf.~{\cite{bikeev2025treecoverssize2,LMSZ2026}}]\label{lem:transfer}
Fix integers $d,k\ge1$ and constants $\alpha\ge1$, $\beta\ge0$. Suppose that for every $D=3^h+1$ there are $k$ spanning trees of $G_{d,D}$ satisfying
\[
 \min_i \dist_{T_i}(p,q)\le\alpha\norm{p-q}_\infty+\beta
 \qquad(p,q\in V(G_{d,D})).
\]
Then every nonempty finite $X\subseteq\R^d$ admits an $(8\alpha,k)$-tree cover with Euclidean edge lengths.
\end{lemma}

\begin{proof}
Translate $X$ into the nonnegative orthant. For each integer $m\ge1$, scale the grid and its trees by $1/m$, choosing $h$ large enough that $X\subseteq[0,3^h/m]^d$. Round each $x\in X$ to a grid vertex $p_x$ with $\norm{x-p_x}_\infty\le 1/(2m)$. If $x\ne p_x$, attach $x$ to $p_x$ in every tree by an edge of length $\norm{x-p_x}_2\le\sqrt d/(2m)$. For each $x,y\in X$, some tree then connects them at cost at most
\[
 \frac{\sqrt d}{m}+\alpha\norm{p_x-p_y}_\infty+\frac{\beta}{m}
 \le \alpha\norm{x-y}_2+\frac{\alpha+\beta+\sqrt d}{m}.
\]
Apply Gupta's Steiner point removal theorem~\cite{gupta2001steiner} (\Cref{lem:steiner}) to each tree with terminal set $X$, increasing distances by at most a factor of eight. Giving each edge its Euclidean length can only shorten paths, which still dominate Euclidean distance by the triangle inequality. There are only finitely many $k$-tuples of trees on $X$ with these edge lengths. One tuple therefore occurs for arbitrarily large $m$, and letting $m\to\infty$ for this tuple gives stretch at most $8\alpha$.
\end{proof}

\begin{proof}[Proof of the upper bound in \Cref{thm:main}]
Apply \Cref{lem:transfer} to \Cref{lem:unit} with $k=d$, $\alpha=A_d$ and $\beta=B_d$.
The resulting $d$ trees have precisely the given points as their vertices and use Euclidean edge lengths. Their stretch is at most
\[
  8A_d=24(d+1)\cdot 3^{\,2(2d)^d+1},
\]
independently of the cardinality and the aspect ratio of the point set.
\end{proof}

\section*{Statement on the Use of AI}

We used OpenAI's ChatGPT (GPT-5.6, GPT-6 Astra) and Codex during the research and preparation of this paper. 

For the upper bound, we discovered an alternative construction of a constant-distortion two tree covers for $\mathbb{R}^2$ last year, considering trees as "blocks" and "doors" and processing the connections inside the blocks by induction, but had difficulty extending it to $\mathbb{R}^d$. This idea was formalized by GPT-6.3 Astra and extended to $\mathbb{R}^d$ with substantial refinement (for connections between incident blocks, see \Cref{sec:overview}).

For the lower bound, we originally proved a polynomial-distortion lower bound for two tree covers in $\mathbb{R}^3$ last year using a ``robust cycle'' technique (may be of independent interest), however failed to extend this approach to $\mathbb{R}^d$. Through interactions with GPT-6 Astra we got the initial proof more closely related to the method in Theorem~6 of~\cite{bikeev2025treecoverssize2}. And in recent days, we realized the implicit transformation from tree covers to sparse neighborhood covers within the new proof, and then strengthened it (from $\polylog n$ stretch-loss in euclidean spaces to constant stretch-loss in arbitrary metric spaces) with the help of GPT-6.3 Astra.

These intermediate drafts mentioned above are available at the following URL: \url{https://github.com/XhyDds/EuclideanTreeCover}.

The authors have carefully verified all mathematical arguments. The authors take full responsibility for
the correctness of all results and the final presentation of this paper.

\bibliographystyle{alpha}
\let\originalbibliography\thebibliography
\renewcommand{\thebibliography}[1]{\originalbibliography{#1}\setlength{\itemsep}{1.5pt}}
\bibliography{citations}

\appendix
\section{Tree Covers on Doubling Metrics}\label{app:doubling}

We prove \Cref{cor:doubling}. The upper bound follows from the covering numbers of balls. For the lower bound we use grids with the $\ell_\infty$ metric. This lets us control the doubling constant by subdividing cubes.

\begin{definition}[Doubling dimension, {\cite{GKL2003}}]\label{def:doubling}
The \emph{doubling constant} $\lambda(X)$ is the least integer $\lambda$ such that each ball of radius $R>0$ in $X$ can be covered by $\lambda$ balls of radius $R/2$ with centers in $X$. We set $\lambda(X)=\infty$ if no such integer exists. The \emph{doubling dimension} is $\log_2\lambda(X)$.
\end{definition}

\begin{lemma}[Le Donne and Rajala~{\cite{LDR2015}}]\label{lem:assouad}
Suppose that for some $C\ge1$ and $a>0$, every ball of radius $R$ in $X$ can be covered by at most $C(R/r)^a$ balls of radius $r$ whenever $0<r<R$. Then $\AN(X)\le\lfloor a\rfloor$, with a diameter constant depending only on $C$ and $a$.
\end{lemma}

\paragraph{The reduction to Euclidean grids.}
Let $X_L=\{0,\ldots,L\}^d$. For $x,y\in X_L$,
\[
 \norm{x-y}_\infty\le \norm{x-y}_2\le\sqrt d\,\norm{x-y}_\infty.
\]
Multiplying the edge lengths in an $(\alpha,k)$-tree cover for the sup norm by $\sqrt d$ gives a $(\sqrt d\,\alpha,k)$-tree cover for the Euclidean norm. In particular, by \Cref{lem:sc-euclidean,thm:cover}, a common stretch bound on these grids for all $L$ requires $k\ge d$. In the other direction, a Euclidean tree cover already dominates the sup norm and its stretch increases by at most $\sqrt d$.

\begin{proof}[Proof of \Cref{cor:doubling}]
Let $X$ be $D$-doubling. For $0<r<R$, iterating the doubling condition $\lceil\log_2(R/r)\rceil$ times covers each ball of radius $R$ by at most
\[
 2^{D\lceil\log_2(R/r)\rceil}\le 2^D(R/r)^D
\]
balls of radius $r$. By \Cref{lem:assouad,lem:compactness,thm:parameters},
\[
 \tc(X)\le\AN(X)+1\le D+1
\]
with stretch depending only on $D$.

For the lower bound, take $X=(\R^D,\norm{\cdot}_\infty)$. Its balls are cubes, and bisecting every coordinate interval covers each cube by $2^D$ cubes of half the radius. The grids above with $d=D$ give $\tc(X)\ge D$. The Euclidean upper bound in \Cref{thm:main} and the norm comparison give $\tc(X)\le D$.

For the class of finite $D$-doubling metrics, the centers of the covering balls must belong to the finite space. Let $D\ge2$ and $d=\lfloor D/2\rfloor$. In $X_L$ with the sup norm, a ball of radius $R$ lies in a cube of side $2R$. Divide this cube into $4^d\le 2^D$ subcubes of side $R/2$. In each occupied subcube choose a grid point as the center of a ball of radius $R/2$. These balls cover the original ball, so $X_L$ is $D$-doubling. The grid lower bound gives $k\ge\lfloor D/2\rfloor$ for any stretch bound uniform in $L$. For $D=1$ the lower bound of one tree is immediate.
\end{proof}

\end{document}